# Interfacial vitrification dominates plant-protein adsorption at air-water interfaces — a paradigm shift with implications for the protein transition

Wanting Yin[1], Ployfon Boonkor[1], Penghui Shen[1], Mark van Leeuwen[1], Rajeev Ramesh[1], Baohu Wu[2], Egor Bersenev[3], Jack Yang[1], Xingfa Ma[1,*], Jasper Landman[1,*], Leonard M.C. Sagis[1,*]

1 Laboratory of Physics and Physical Chemistry of Foods, Wageningen University and Research, Bornse Weilanden 9, 6708WG Wageningen, The Netherlands

2 Jülich Centre for Neutron Science (JCNS) at Heinz Maier-Leibnitz Zentrum (MLZ), Forschungszentrum Jülich GmbH, Lichtenbergstr. 1, 85748 Garching, Germany

3 European Synchrotron Radiation Facility (ESRF), 71 Avenue des Martyrs, CS 40220, 38043 Grenoble, France

***** Corresponding authors: Leonard.Sagis@wur.nl, Jasper.Landman@wur.nl, maxingfa01@hotmail.com

# Abstract

Progress in developing plant-based foams and emulsions is slow and largely empirical, mostly relying on extensive ingredient screening. These products are highly sensitive to natural variations in subtle aspects of protein chemistry, specifically the heterogeneous distribution of hydrophobic and charged patches on their surface. This causes significant batch-to-batch variations in functionality, making performance hard to predict. Current understanding of plant protein behavior at interfaces assumes they unfold extensively at interfaces, forming two-dimensional gel structures, which govern interfacial properties and stability. Here, we show using microscopy, X-ray scattering, and adsorption measurements that this assumption is incorrect: plant proteins actually form glass-like interfaces, with vitrification governed by short-range interactions between protein surfaces. Bridging the functionality gap for plant-based proteins requires refocusing our field away from screening and applying modifications for improved 2D-gelling behavior toward identifying which protein surface features govern interfacial functionality, allowing more rational design of plant-based foods.

# Main

Progress in the protein transition is currently constrained by incomplete mechanistic understanding of plant protein behavior. Despite advances in plant protein processing, achieving consistent functionality remains a major challenge, particularly in foams and emulsions[1-3]. Interfacial behavior varies with source, batch and storage conditions, leaving formulation largely a trial-and-error process[3,4]. Existing protein modification strategies have not consistently overcome these challenges. A mechanistic understanding of protein assembly at interfaces is essential to move beyond empirical screening towards more rational strategies for controlling alternative protein functionality.

Protein adsorption at fluid interfaces is traditionally described as diffusion from the bulk solution, interfacial penetration, followed by unfolding and molecular rearrangement[5,6]. This framework emphasizes adsorption characteristics and conformational flexibility of individual proteins[7,8]. Accordingly, modification strategies such as protein unfolding, hydrolysis and controlled aggregation have been widely explored, yet outcomes remain inconsistent[9-11]. This suggests conventional descriptions of protein adsorption do not fully capture the collective behavior emerging as proteins accumulate and interact at interfaces.

Behaviors that conventional models cannot fully explain include the weak power-law frequency dependence of interfacial elasticity and stretched-exponential stress relaxation under step strain, which both indicate a broad distribution of relaxation times and dynamic heterogeneity[12-14]. Plant proteins have also been shown to form disordered, solid-like interfacial layers within minutes of adsorption, with little subsequent change in film thickness over several hours, suggesting a rapid onset of structural arrest[15-17].

It remains unclear whether this structural arrest is governed by formation of interconnected protein networks (gelation) or restricted molecular mobility arising from crowding/jamming (vitrification). Distinguishing between these mechanisms is important because they imply different strategies for controlling interfacial properties: promoting network formation for gelation, versus tuning intermolecular interactions and packing for vitrification. Understanding which mechanism controls interfacial film formation could help explain the inconsistent behavior of plant proteins and guide developments towards more predictable functionality. Gelation has become the default explanation for structural arrest, with its mechanistic validity rarely questioned. Here, we hypothesize that vitrification governs this process across a broad temperature range, with long-term rearrangement driven by physical aging analogous to α- and β-relaxation in molecular glasses[18].

To test this, we studied interfacial assembly and adsorption dynamics of globulins extracted from six pulses. Combining surface pressure-controlled and time-resolved Langmuir trough experiments with atomic force microscopy (AFM) and grazing-incidence small-angle X-ray scattering (GISAXS) structural evolution was tracked during compression and aging at constant surface pressure. Using drop tensiometry, surface pressure was measured over time from 5 to 60 °C, and a stretched-exponential adsorption model was developed based on fast β-relaxation involving local rearrangements, with an Arrhenius-type temperature dependence of its relaxation time, and slower α-relaxation involving collective structural rearrangements, with Vogel–Fulcher–Tammann (VFT)-like behavior[19,20]. Together, our findings support a glass-like description of plant protein-stabilized interfaces, where mechanical behavior emerges from densely packed dynamically constrained rearrangements rather than interconnected gel networks. This highlights protein surface chemistry as the main target for controlling interfacial functionality by tuning intermolecular interactions, structural arrest and relaxation dynamics, rather than improved protein unfolding. Our study reshapes the mechanistic understanding of plant protein interfacial functionality, thereby opening new pathways for its rational design.

# Results

## Distinct interfacial morphologies and aging behavior of pulse proteins

**Fig. 1: AFM characterization of pulse protein-stabilized air–water interfaces.**

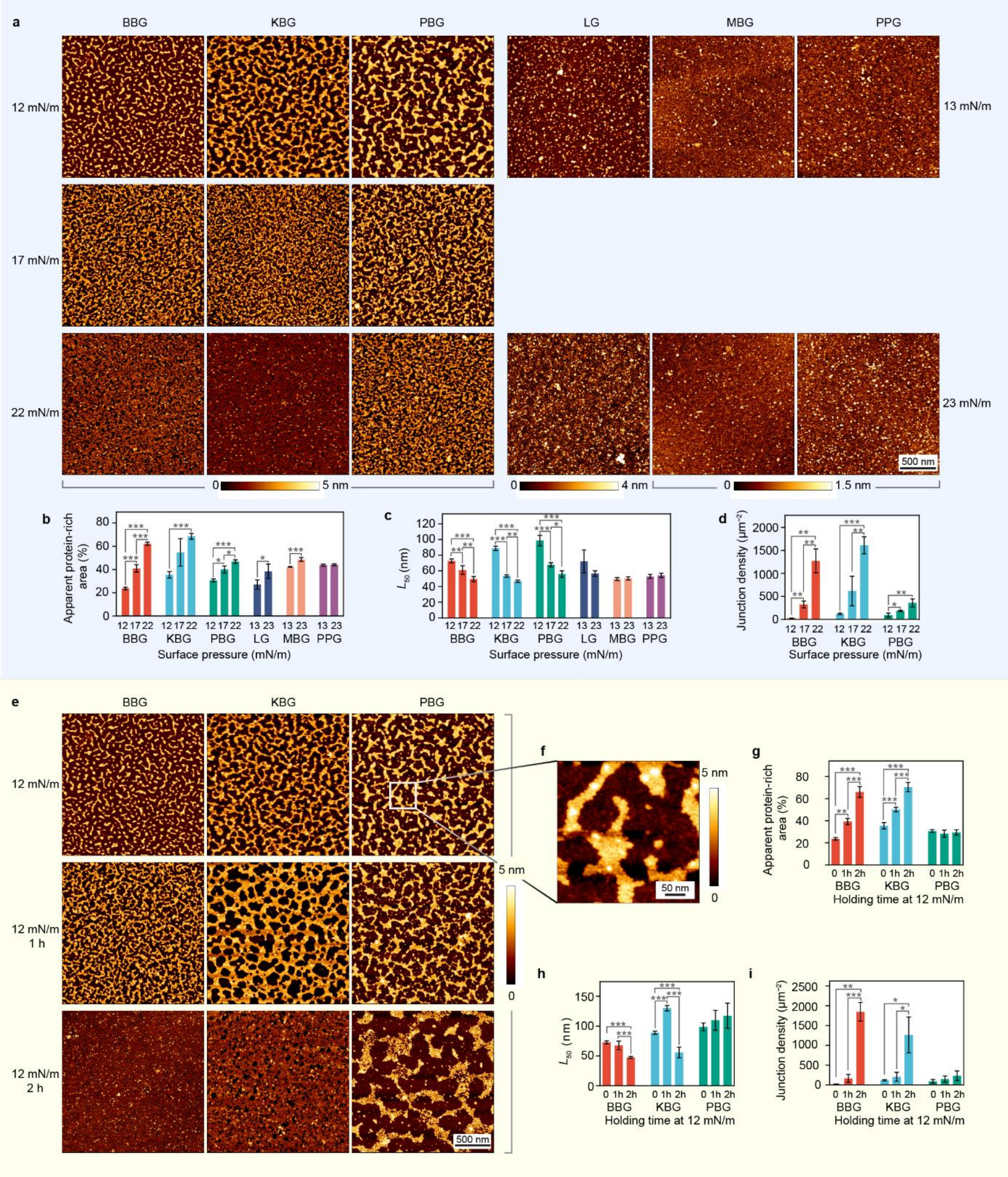

Blue-shaded panels (**a**–**d**) show variations with surface pressure: **a,** AFM images of Langmuir–Blodgett films; **b,** apparent protein-rich area fraction; **c,** PSD-derived median length scale ($L_{50}$); and **d,** junction density. Yellow-shaded panels (**e**–**i**) show interfacial aging at 12 mN/m: **e,** AFM images after holding for 0, 1 and 2 h; **f,** AFM images acquired over smaller scan areas of PBG aged for 0 h; **g,** apparent protein-rich area fraction; **h,** $L_{50}$; and **i,** junction density. Junction density was analyzed for BBG, KBG and PBG only. Images: $2 \times 2\ \mu m^2$, $512 \times 512$ pixels. Data are mean ± s.d. ($n \geq 3$ images per condition). Only significant differences are shown (* $P < 0.05$, ** $P < 0.01$, *** $P < 0.001$). LG images were previously reported in Ref. [16], and MBG and PPG images at 23 mN/m in Ref. [21].

We compared the structures formed at air–water interfaces by globulin-rich fractions from six pulses: three varieties of *Phaseolus vulgaris*: black turtle bean (BBG), red kidney bean (KBG) and pinto bean (PBG); and lentil (*Lens culinaris*; LG), mung bean (*Vigna radiata*; MBG) and pigeon pea (*Cajanus cajan*; PPG). Protein content, solubility and composition are summarized in Supplementary Note 1.

At comparable surface pressures, the six pulse proteins formed distinct interfacial morphologies (Fig. 1a). Common bean proteins BBG, KBG and PBG formed characteristic strand-like structures with varying densities, whereas LG, MBG and PPG exhibited more densely packed and spatially heterogeneous structures. Increasing surface pressure generally increased the apparent protein-rich area fraction, indicating progressively denser interfacial structures (Fig. 1a–b). The common bean proteins underwent particularly pronounced changes in their branch-like morphology. With increasing surface pressure, junction density and skeleton length density increased markedly, while the median length scale derived from power spectral density (PSD) analysis ($L_{50}$) and apparent structural width decreased, indicating finer and more interconnected structures (Fig. 1c–d and Extended Data Fig. 1a–b). LG, MBG and PPG already exhibited densely packed structures at the lowest surface pressure examined (13 mN/m) and changed relatively little upon further compression (Fig. 1a–c). These distinct morphologies may reflect different pathways of structural organization. The strand-like structures formed by BBG, KBG and PBG, and their increasing connectivity upon compression, resembled patterns associated with spinodal decomposition, a form of phase separation in which spontaneous density fluctuations develop into interconnected domains[22]. The more discrete, rounder aggregates of LG, MBG and PPG resemble nucleation-and-growth-like organization, in which individual nuclei form and expand[23,24].

At constant surface pressure of 12 mN/m, common bean proteins showed distinct structural changes over 2 h (Fig. 1e–i). BBG evolved from relatively discontinuous structures into denser, finer and more interconnected structures, characterized by increased apparent protein-rich area fraction, junction density and skeleton length density, and decreased structural width (Fig. 1e, g, i and Extended Data Fig. 1c–d). KBG exhibited a nonmonotonic structural evolution, with initial increases in $L_{50}$ and structural width after 1 h, followed by formation of finer, more branched structures similar to BBG after 2 h, indicating transient coarsening followed by structural refinement (Fig. 1e and Extended Data Fig. 1d). In contrast, PBG showed little morphological change after 1 h and developed relatively coarser structures after 2 h, although its overall morphological evolution was less pronounced than that of BBG and KBG (Fig. 1e–i and Extended Data Fig. 1c–d). Together, these observations demonstrate that interfacial structural rearrangement continued even at constant surface pressure, generally accompanied by progressive densification.

Higher-magnification AFM images revealed densely packed, approximately spherical protein particles within these structures (Extended Data Fig. 2). Apparent lateral sizes of protein particles from the images were comparable to sizes measured in solution by dynamic light scattering (DLS), and showed no obvious changes during aging (Extended Data Fig. 3). The persistence of compact protein particles does not support extensive unfolding at the air–water interface.

Overall, all six proteins formed spatially heterogeneous interfaces, with distinct morphologies potentially reflecting different phase separation pathways. The three common bean proteins, which shared highly similar compositions (Supplementary Fig. 1a), also formed more similar interfacial morphologies. Yet they differed markedly in how their structures evolved during aging. These rearrangements, including transitions from coarser to finer features, suggest structural relaxation across multiple length scales.

## In-situ measurements of protein interfacial structure during compression

**Fig. 2: Evolution of lateral GISAXS scattering intensity during interfacial compression.**

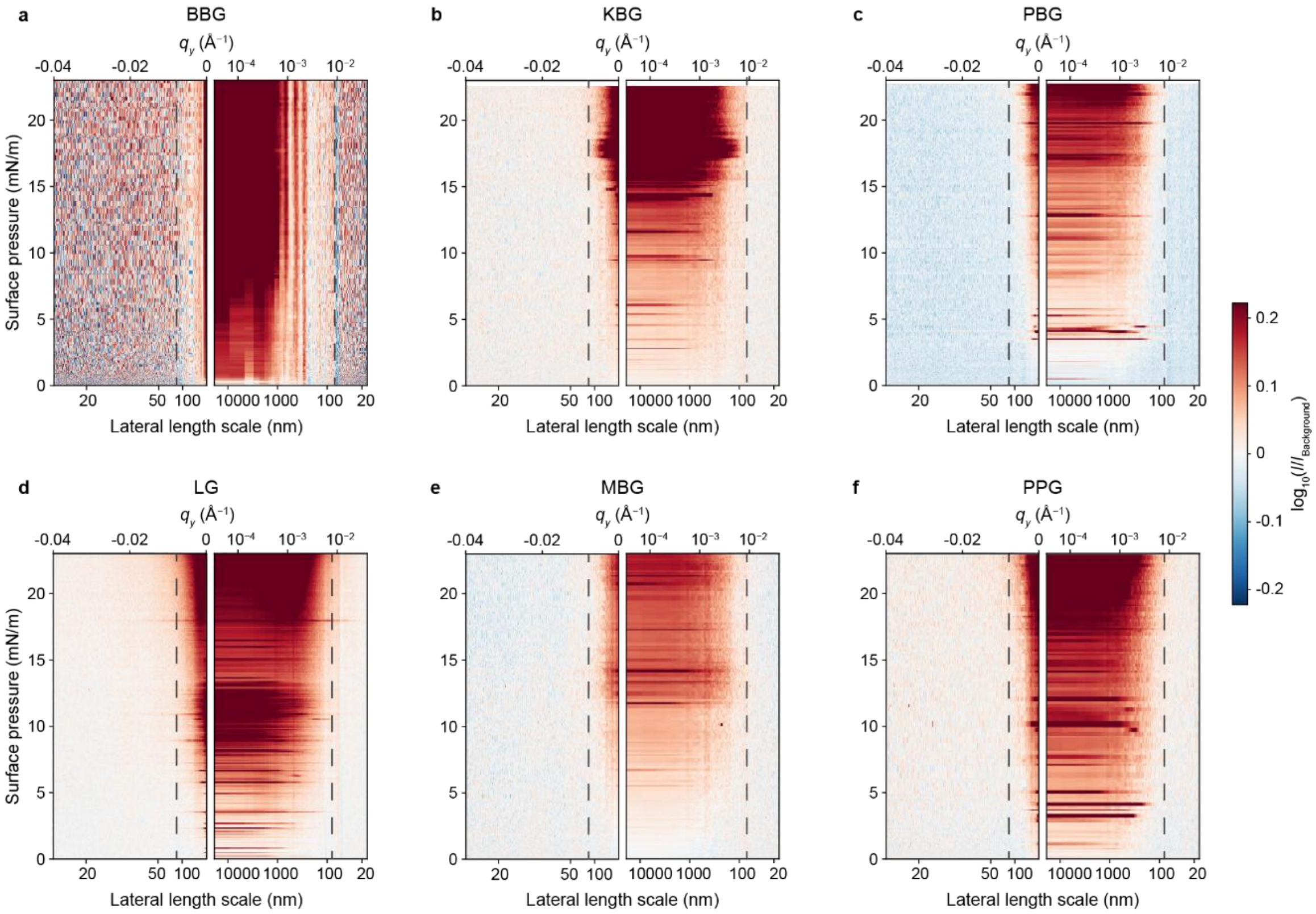

Heat maps of the background-normalized lateral scattering intensity as a function of lateral length scale and surface pressure for **a,** BBG; **b,** KBG; **c,** PBG; **d,** LG; **e,** MBG; and **f,** PPG. The lateral length scale was calculated as $2\pi/|q_y|$, with the corresponding $q_y$ shown on the upper axis. The left and right halves of each panel display the data on linear and logarithmic $|q_y|$ scales, respectively. Intensity profiles were obtained from a 100-pixel-wide horizontal band centered at $q_z = 0.045$ Å$^{-1}$. At each $q_y$ position, the intensity ($I$) was normalized to the mean intensity of the first five frames ($I_{\text{background}}$) and expressed as $\log_{10}(I/I_{\text{background}})$. Vertical dashed lines indicate a lateral length scale of 80 nm.

To complement the AFM observations and exclude potential drying artifacts, we performed in situ GISAXS measurements during compression in a Langmuir trough. GISAXS intensity reflects the scattering contributions of interfacial structures at different length scales. The evolution of scattering intensity with increasing surface pressure revealed two distinct regimes: (i) at smaller lateral length scales ($\lesssim 80$ nm), the scattering intensity remained relatively unchanged, whereas (ii) at larger lateral length scales ($\gtrsim 80$ nm), the scattering intensity increased, with this enhancement progressively extending towards smaller length scales (Fig. 2). For all proteins, scattering intensity changes emerged below ~3 mN/m, initially at lateral length scales $\gtrsim 125$ nm. With increasing surface pressure, scattering intensity at these scales increased (Fig. 2), consistent with the progressive interfacial densification observed by AFM (Fig. 1a,b). For all proteins except BBG, the enhanced scattering extended toward smaller length scales, reaching ~80 nm, consistent with increasing structural heterogeneity and interfacial roughness[25,26]. In contrast, scattering intensity below ~80 nm changed little during compression, suggesting that smaller structural features formed and became kinetically arrested at an early stage. Given the protein particle sizes of 8–15 nm (Extended Data Fig. 3), this characteristic length scale corresponds to approximately 5–10 protein particle diameters, suggesting kinetic arrest at the level of small protein aggregates.

**Fig. 3: Evolution of GISAXS simulation model fitting parameters during interfacial compression.**

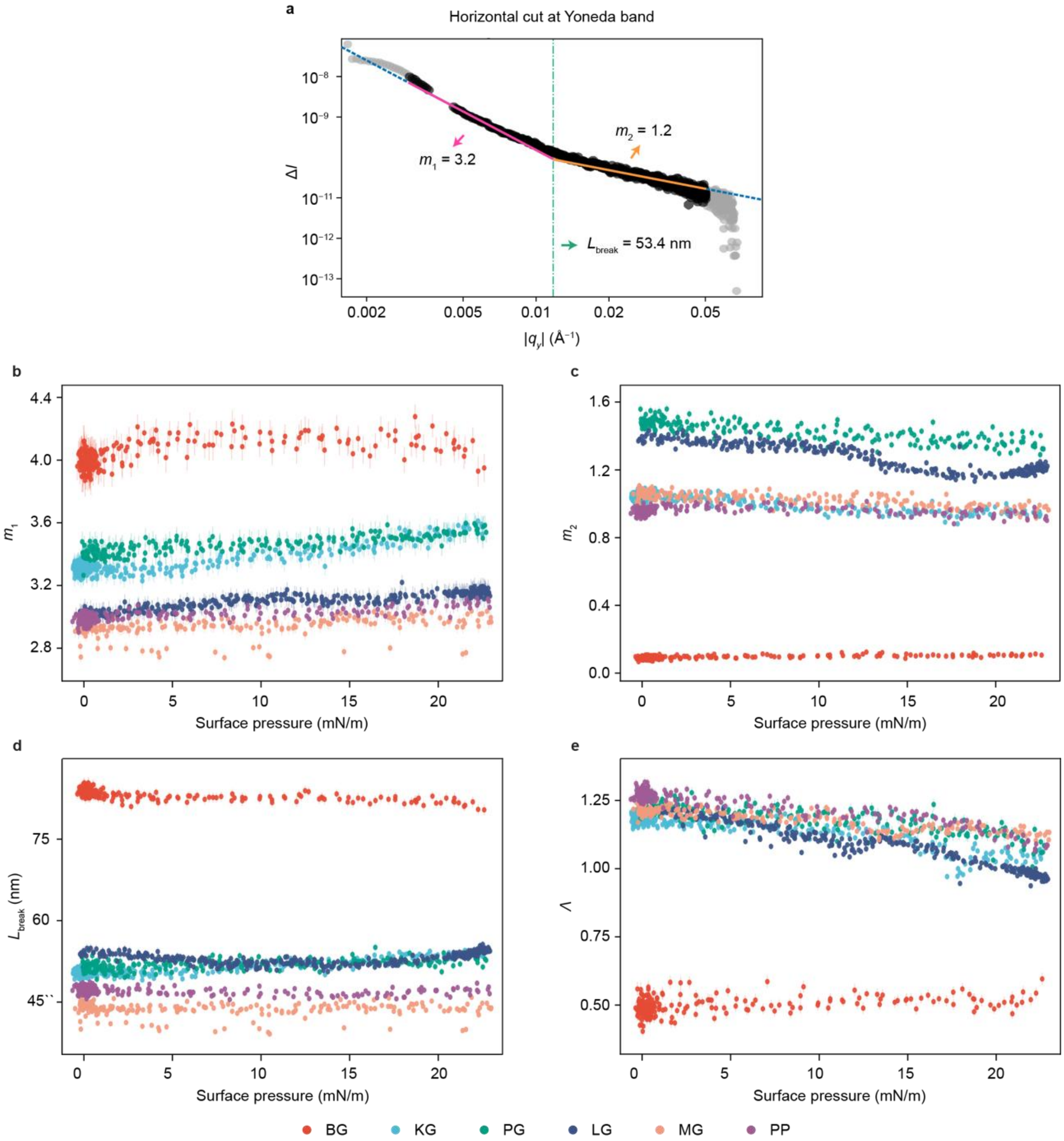

Key parameters obtained by fitting GISAXS data using the simulation model described in Supplementary Note 3. **a,** Representative fit of the broken-power-law model (Supplementary Eq. 3) to the horizontal scattering intensity profile within the Yoneda band for LG at 20 mN/m. The exponents $m_1$ and $m_2$ describe the power-law behavior in the low- and high-$|q_y|$ regimes, respectively. Black dots represent the background-subtracted scattering intensity ($\Delta I$) within the fitting range, while gray dots indicate data outside this range. Pink and orange solid lines represent the fitted power laws in the low- and high-$|q_y|$ regimes, respectively, with blue dashed lines showing their extrapolations. The green dashed line indicates the crossover wavevector ($q_{break}$), from which the characteristic lateral length scale ($L_{break}$) was calculated as $2\pi/|q_{break}|$. b–e, Evolution of the fitted parameters during interfacial compression: **b,** $m_1$; **c,** $m_2$; **d,** $L_{\text{break}}$; and **e,** anisotropy parameter ($\Lambda$) obtained from vertical linecut fitting (Supplementary Eq. 5). Each point represents an individual GISAXS frame.

Yoneda-band GISAXS profiles exhibited two power-law regimes for all proteins except BBG, further distinguishing their structural organization across lateral length scales (Fig. 3 and Supplementary Figs. 6–11). At smaller length scales ($\lesssim$50 nm), the power-law exponent $m_2$ ranged from ~1.0 to 1.6 (Fig. 3c), consistent with mass-fractal-like scattering from linear or chain-like structures[27,28]. This interpretation agrees with the strand-like protein assemblies observed by AFM for BBG, KBG and PBG (Fig. 1 and Extended Data Fig. 2). Although distinct chain-like structures below 50 nm were not evident in the AFM images of LG, MBG and PPG, their scattering behavior suggests approximately one-dimensional structural correlations at these scales. The higher $m_2$ values observed for PBG and LG (1.2–1.6) may indicate greater spatial filling within this structural regime. At larger length scales ($\gtrsim$50 nm), $m_1$ ranged from ~2.8 to 3.6 (Fig. 3b). These exponents may reflect scattering contributions from irregular protein-rich domains and interfacial roughness, with values between 3 and 4 consistent with surface-fractal scattering under the conventional three-dimensional SAXS framework[29,30]. The lower $m_1$ values observed for LG, MBG and PPG relative to KBG and PBG may indicate greater interfacial morphological complexity[31]. The crossover between the two regimes occurred at ~40–55 nm (Fig. 3d), comparable to the boundary between compression-sensitive and relatively stable scattering features in Fig. 2, and identifies a characteristic transition between two levels of structural organization. The anisotropy parameter $\Lambda$ (Supplementary Eq. 5) quantifies the relative contributions of $q_y$ and $q_z$ to the scattering decay (Fig. 3e). Across all proteins, $\Lambda$ progressively decreased from approximately 1.2 toward unity with increasing surface pressure, indicating a gradual reduction in the anisotropy of the fitted scattering behavior during compression. The distinct GISAXS response of BBG is discussed in Supplementary Note 3.

Overall, the GISAXS results identify two levels of interfacial structural organization: smaller, nearly linear protein assemblies and larger, heterogeneous protein-rich aggregates with rough morphologies. The limited changes in $m_2$ at surface pressures below 10 mN/m (Fig. 3c), together with the stable scattering intensity at smaller length scales, suggest that the smaller structural units formed and became kinetically arrested at an early stage during compression. In contrast, the increasing large-scale scattering intensity indicates continued structural reorganization and progressive interfacial densification. Combined with the pronounced spatial heterogeneity of the protein assemblies, these scale-dependent changes are consistent with structural relaxation across multiple length scales.

## Temperature-dependent interfacial relaxation reveals glass-like dynamics (551 words)

**Fig.4: Dual-mode adsorption relaxation parameters.**

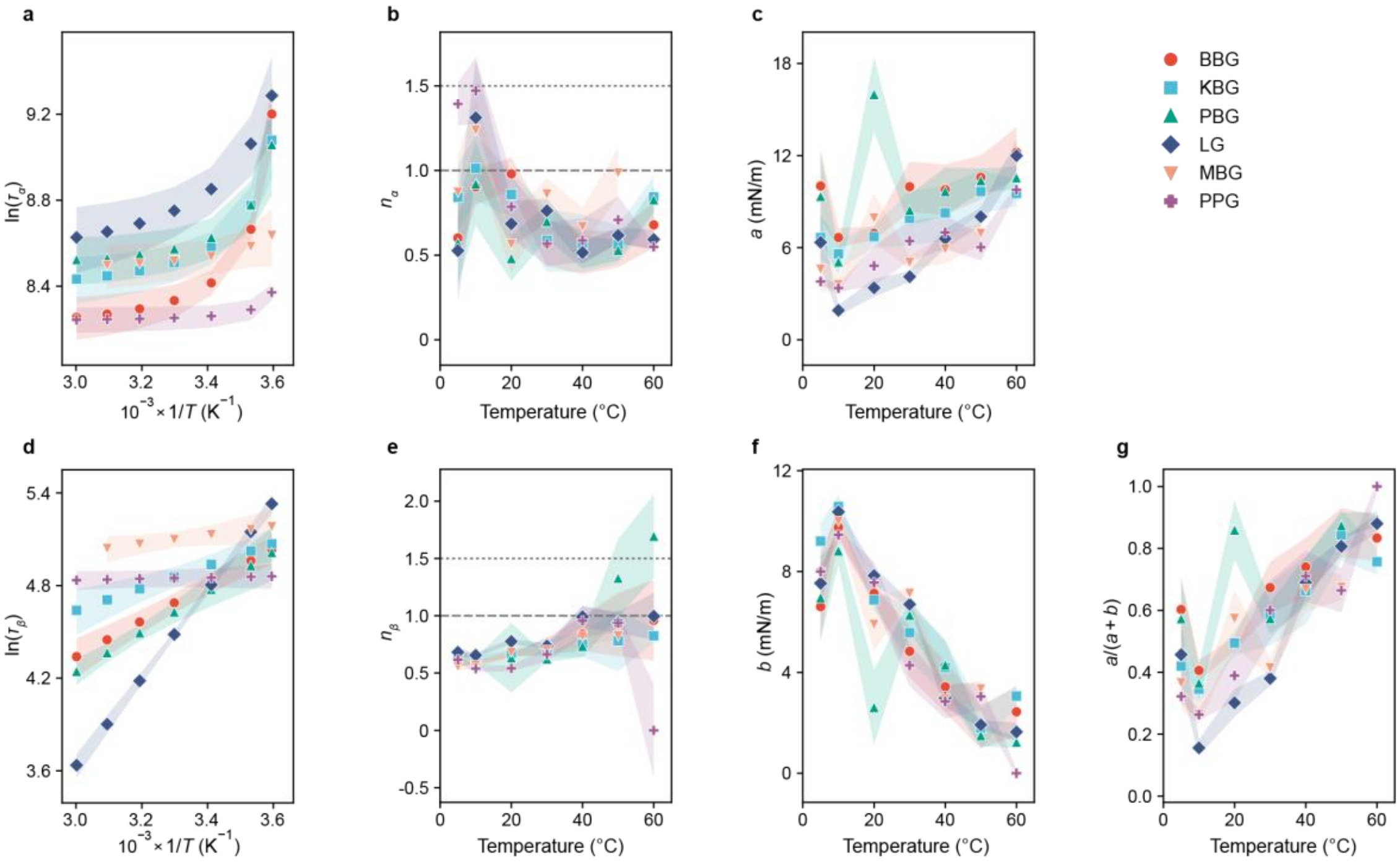

α-relaxation parameters **a–c**: a, logarithmic relaxation time, $\ln(\tau_\alpha)$; b, stretching exponent, $n_\alpha$; and c, amplitude, $a$. **d–f,** Corresponding β-relaxation parameters: $\ln(\tau_\beta)$, $n_\beta$ and $b$. **g,** contribution of α-relaxation to the total relaxation amplitude, calculated as a/(a + b). Relaxation times (**a,d**) are plotted against inverse temperature (1/T, $K^{-1}$), whereas all other parameters are plotted against temperature (°C). All obtained by jointly fitting the mean adsorption curves across temperatures using Equation 13–15. Shaded bands in **a–f** are bootstrap standard deviation, calculated from 500 residual block-bootstrap refits. Dashed lines in **b** and **e** indicate $n_\alpha$, $n_\beta$ =1.0, dotted lines indicate $n_\alpha$, $n_\beta$ =1.5 (the theoretical value of the stretch exponent for a gel).

Building on the evidence of nanoscale interfacial structures formed at low surface pressures which remained largely unchanged during compression, together with multiscale structural rearrangements observed by AFM and GISAXS, we hypothesized that pulse proteins form glass-like structures at air–water interfaces. To test this, we developed a dual-mode model incorporating generalized exponential functions for α- and β-relaxation, commonly used to describe relaxation in molecular glasses and gels (Methods, Eqs. 13–15).

This model assumes that pulse proteins rapidly form kinetically arrested structures upon adsorption, after which slow structural relaxation becomes rate-limiting for further adsorption. Local and larger-scale collective rearrangements promote densification in some regions while creating additional interfacial space in others, allowing further protein adsorption and leading to progressive interfacial densification and increasing surface pressures. The relaxation exponents $n_a$ and $n_b$ characterize these dynamics: glasses typically exhibit stretched-exponential relaxation ($n_a < 1$ and $n_b < 1$), whereas gels can exhibit compressed-exponential α-relaxation ($n_a \approx 1.5$)[29].

The model successfully described temperature-dependent adsorption curves of all six pulses (Fig. 4). During initial adsorption, surface pressures increased approximately proportionally to the square root of time, consistent with diffusion-controlled adsorption (Eq. (12))[5]. This regime lasted only tens of seconds (Source Data Fig. 4), after which the adsorbed proteins at the interface may have formed initial small-scale structures and undergone kinetic arrest. The subsequent surface pressure evolution was well described by fast β-relaxation associated with small-scale local structural rearrangements and slow α-relaxation associated with larger-scale collective reorganization[32,33]. The temperature dependence of β-relaxation was modeled using an Arrhenius relationship, with $\ln(\tau_\beta)$ varying approximately linearly with inverse absolute temperature (Eq. 14) (Fig. 4d); α-relaxation followed a Vogel–Fulcher–Tammann (VFT)-like temperature dependence (Eq. (15)). Incorporating these dependencies yielded consistent fits across all six proteins: for all, β-relaxation occurred over tens to hundreds of seconds, whereas α-relaxation occurred over thousands of seconds (Fig. 4a & d). Fitted exponents of both relaxation processes were predominantly between 0 and 1, indicating stretched-exponential kinetics (Fig. 4b & e). Such behavior is consistent with a broad distribution of relaxation times and heterogeneous interfacial dynamics characteristic of glass-forming systems, rather than the compressed-exponential relaxation observed in gels, which is associated with cooperative rearrangements driven by release of internal stresses[34,35]. The only exception was PPG at 5 and 10 °C, where the α-relaxation exponent approached 1.5. However, β-relaxation dominated the surface pressure evolution under these conditions, with the relative α-relaxation amplitude $a/(a + b)$ below 0.4 (Fig. 4g). The elevated $n_\alpha$ could therefore reflect fitting uncertainty rather than gel formation, which would require further experimental confirmation.

Increasing temperature shortened both relaxation times and increased the contribution of slow α-relaxation to the total relaxation amplitude, $a/(a + b)$ (Fig. 4g). This indicates faster collective structural rearrangements at elevated temperatures, while β-relaxation may become too rapid to be resolved separately.

Together, these results support a picture of heterogeneous, glass-like relaxation at pulse protein interfaces. We propose that, following the initial diffusion-dominated adsorption stage, lateral phase separation promotes the formation of protein-rich interfacial regions. As proteins become increasingly densely packed within these regions, neighboring particles constrain each other's mobility through caging, giving rise to glassy dynamics and kinetic arrest of local structures. Subsequent structural relaxation may create additional available interfacial area, allowing further protein adsorption and gradual densification of the interfacial structure.

## Protein surface properties potentially shape interfacial assembly and organization

**Fig. 5: Surface properties of pulse proteins.**

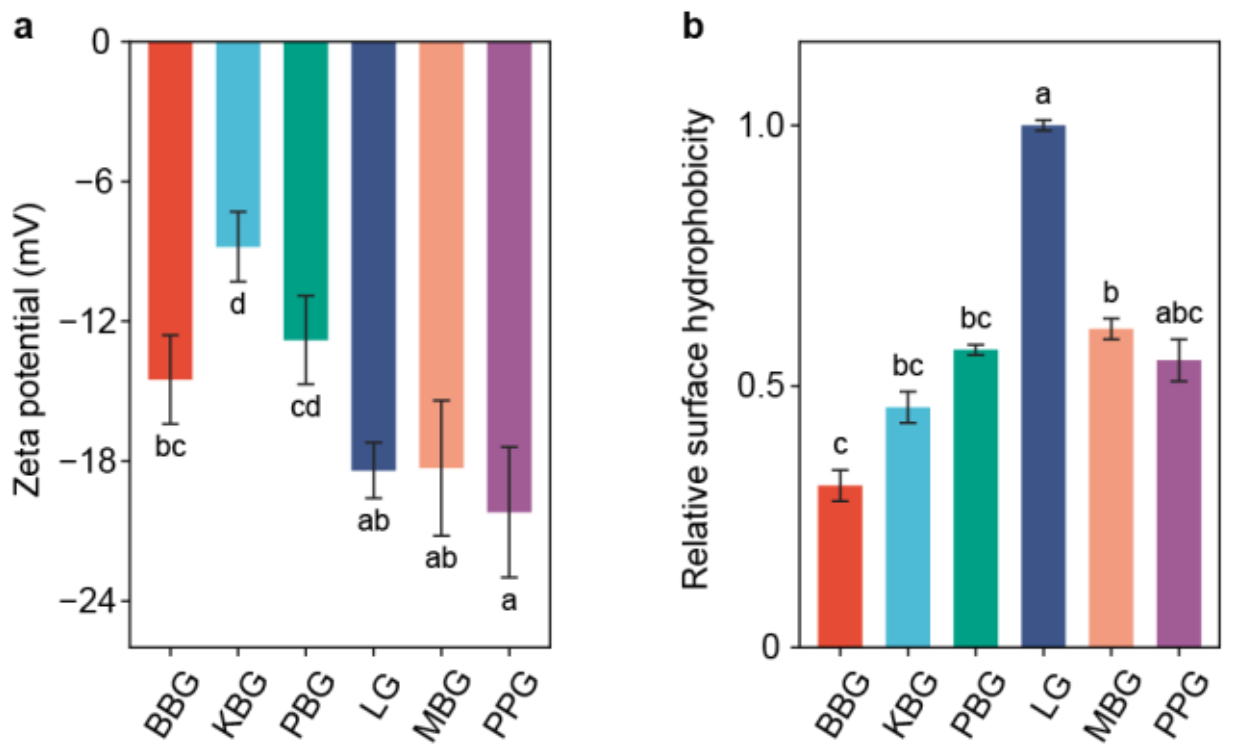

**a,** Zeta potential, and **b,** Relative surface hydrophobicity of the six globulin fractions.

The formation of glass-like structures at air–water interfaces suggests the interfacial functionality of pulse proteins, which ultimately influences the macroscopic rheological properties and texture of foams, emulsions and emulsion gels, depends not only on the intrinsic properties of individual proteins but also on their intermolecular interactions and the resulting supramolecular organization during adsorption.

To explore the relationship between protein surface properties and interfacial assembly, we measured the surface charge and hydrophobicity of all six proteins (Table 1). Following adsorption, favorable protein–protein interactions can promote lateral aggregation and phase separation into protein-rich and protein-poor domains. Depending on the thermodynamic stability of the initially homogeneous state, phase separation can proceed through nucleation and growth or spinodal decomposition. The three common bean proteins (BBG, KBG and PBG), which exhibited spinodal-decomposition-like interfacial morphologies, had lower surface charge magnitudes than LG, MBG and PPG, which showed nucleation-and-growth-like morphologies. Reduced electrostatic repulsion may have facilitated closer protein association and the formation of thermodynamically unstable interfacial states, promoting spinodal-like phase separation[36].

Despite their highly similar protein compositions (Supplementary Fig. 1a), the three common bean proteins formed distinct interfacial morphologies at comparable surface pressures and evolved differently during aging (Fig. 1a & e). These differences may also arise from subtle variations in protein surface chemistry. At 12 mN/m, BBG formed shorter and thinner strands than KBG and PBG. Its higher surface charge magnitude and slightly lower surface hydrophobicity may have limited protein association and the formation of larger structures. In contrast, KBG had the lowest surface charge magnitude and intermediate surface hydrophobicity, potentially facilitating closer protein association and the development of broader structures during 1 h of interfacial aging (Fig. 1e and Extended Data Fig. 1d).

# Discussion

**Fig. 6: Proposed mechanism of glass-like interfacial assembly.**

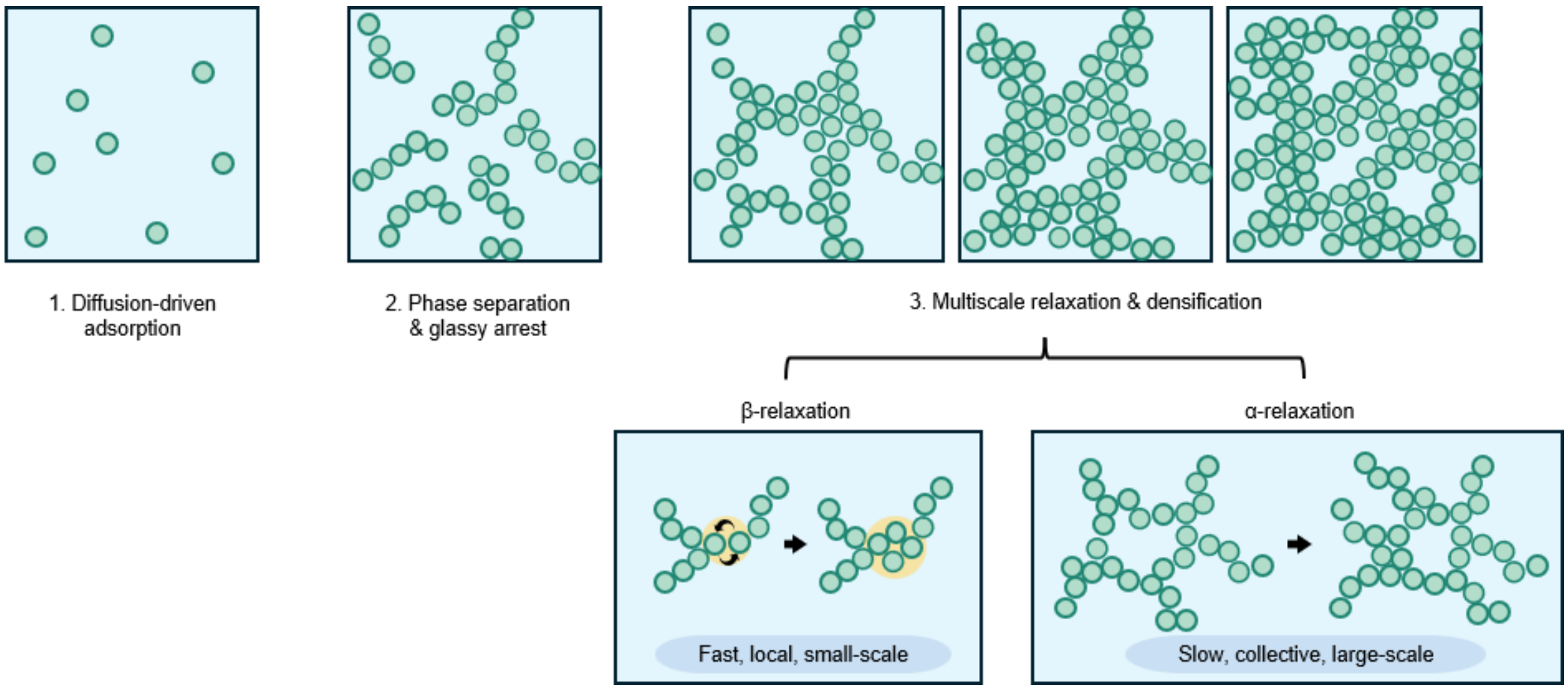

The pronounced structural heterogeneity of pulse protein interfaces, the persistence of smaller-scale structures alongside continued large-scale reorganization during compression, and stretched-exponential behavior of the fitted α-relaxation and β-relaxation collectively support our hypothesis that pulse proteins form glass-like structures at air–water interfaces. We therefore propose a three-stage model of interfacial assembly (Fig. 5): (i) initial diffusion-dominated protein adsorption; (ii) lateral phase separation as the interfacial protein concentration increases, leading to formation of protein-rich domains and onset of structural arrest; (iii) continued structural relaxation across multiple length and time scales, freeing interfacial area for further protein adsorption and progressive interfacial densification.

Whether structural arrest is through gelation or vitrification has important implications for strategies related to improving plant protein functionality. Conventional strategies have largely assumed proteins unfold upon adsorption to form gel-like networks and therefore focused on promoting further unfolding. Unfolding can expose buried hydrophobic groups and strengthen protein–protein interactions, potentially facilitating the formation of mechanically robust gel networks. Mechanical strength and stability of such networks depend on their connectivity, density, and ability to accommodate deformation. Excessively strong attractive interactions may instead induce premature kinetic arrest before dense packing develops, leading to more open and weaker networks. This may help explain why strategies that promote protein unfolding do not consistently improve interfacial functionality.

Although this study does not directly establish whether proteins retain their native conformations upon adsorption, several studies have shown that many proteins can adsorb at air–water interfaces while retaining much of their native structure[37,38]. When they do, their interactions (and thus their structural arrest) are mainly determined by the (patch-wise) distribution of charges and hydrophobic/hydrophilic moieties on their surface, rather than by groups buried in the hydrophobic core. And when the overall interactions are weakly attractive, this may result in glass formation rather than gelation.

These findings suggest a new direction for improving the interfacial functionality of plant proteins by focusing on (and modifying) their molecular surface chemistry. Our comparison of BBG, KBG and PBG further supports this possibility. Despite their highly similar major protein compositions (Supplementary Fig. 1), these three common bean proteins exhibited markedly different interfacial morphologies and aging behaviors, suggesting that subtle differences in protein surface properties may play an important role in interfacial assembly. Phaseolin, the major storage protein of common beans, is a glycoprotein with reported heterogeneity in glycosylation among cultivars, which can substantially affect its physicochemical and functional properties[39,40]. Variations in phaseolin glycosylation may therefore contribute to the distinct interfacial structures formed by these three proteins.

More broadly, glycosylation is just one of several post-translational modifications (PTMs) that can alter protein surface properties, alongside phosphorylation, oxidation and proteolytic processing[41]. These modifications vary with protein maturation, physiological state and environmental conditions, and potentially contribute to differences in surface chemistry among cultivars and production batches[42,43]. Characterizing PTMs could therefore help identify the molecular origins of protein surface properties and their influence on interfacial assembly.

Future research should therefore focus on identifying the molecular surface properties and structural features governing protein–protein interactions and determining how these interactions control structural arrest, collective rearrangements and interfacial performance in foams and emulsions. Such knowledge could guide protein extraction, processing, and targeted protein surface modification strategies to develop improved plant protein ingredients. End users could use simple assays, including periodic acid–Schiff staining, Phos-tag SDS–PAGE and modification-specific immunoblotting, for rapid screening of PTMs in protein ingredients. Ultimately, shifting the focus from protein unfolding to protein surface chemistry establishes a new, physically-grounded direction for the rational design of plant protein ingredients, with the potential to accelerate the protein transition.

# Methods

## Materials

Black turtle beans, red kidney beans and pinto beans were purchased from Valle del Sole (Unidex B.V., The Netherlands). Dehulled red lentils were purchased from Trouw B.V. (Rotterdam, The Netherlands), and dehulled mung beans and pigeon peas were purchased from Raitip and Suanpana (Thailand), respectively. Unless otherwise specified, chemicals were purchased from Sigma-Aldrich (USA) and used as received. Ultrapure water (Milli-Q Purelab Ultra, Darmstadt, Germany) was used for all experiments unless otherwise stated.

## Protein extraction process

Globulin fractions from all six pulse were obtained by alkaline solubilization followed by isoelectric precipitation. BBG, KBG and PBG were extracted in the present study, whereas LG, MBG and PPG were obtained from separate previous studies conducted by our group[16,21]. Consequently, minor differences existed in the extraction procedures among the pulse species, as detailed below. Black turtle beans, red kidney beans and pinto beans were soaked in water overnight and manually dehulled. The dehulled beans were homogenized with water at a bean-to-water ratio of 1:8 (w/v) using a blender. As red lentils, mung beans and pigeon peas were obtained in dehulled form, they were first ground into a fine powder using a Hosokawa Multimill equipped with a UPZ fine impact mill (Hosokawa Alpine, Augsburg, Germany) and subsequently mixed with water at a solid-to-water ratio of 1:10 (w/w).

Following hydration, the pH of the dispersions was adjusted using 1 M NaOH. The black turtle bean, red kidney bean, pinto bean and red lentil dispersions were adjusted to pH 8.0, whereas the mung bean and pigeon pea dispersions were adjusted to pH 9.0. The dispersions were stirred for 1 h at room temperature to solubilize the proteins and subsequently centrifuged at ≥13,000

× *g* for ≥15 min to remove insoluble material. The resulting supernatants were collected, adjusted to approximately pH 4.5 using 1 M HCl and maintained at this pH for at least 30 min to induce protein precipitation. The precipitated proteins were then recovered by centrifugation under the same conditions.

The resulting pellets were washed twice with water and redispersed in water at approximately 1:6 (w/w). The pH was adjusted to 8.0 for the black turtle bean, red kidney bean and pinto bean samples and to 7.0 for the red lentil, mung bean and pigeon pea samples to resolubilize the precipitated proteins. The resulting globulin fractions were dialyzed against water for 72 h using dialysis membranes with a molecular-weight cutoff of 12–14 kDa. The dialyzed samples were freeze-dried and stored at 4 °C until further use. The globulin fractions obtained from the six pulses are hereafter referred to as black turtle bean globulin (BBG), red kidney bean globulin (KBG), pinto bean globulin (PBG), lentil globulin (LG), mung bean globulin (MBG) and pigeon pea globulin (PPG).

## Protein content, solubility and protein profile

The protein content and solubility of the pulse globulin fractions were determined using a Flash EA 1112 Series Dumas analyzer (Interscience, The Netherlands), with a nitrogen-to-protein conversion factor of 5.7[44]. Protein content was determined directly from the freeze-dried protein powders.

For solubility measurements, the protein powders were dispersed at 1% (w/w) in 20 mM sodium phosphate buffer ($NaH_2PO_4/Na_2HPO_4$, pH 7.0). The dispersions were mixed for at least 4 h to allow sufficient hydration and dissolution and subsequently passed through 0.22 μm syringe filters to remove insoluble material. The protein content of the soluble fraction was determined using the same Dumas method. Protein solubility was expressed as the protein content of the soluble fraction relative to the total protein initially present in the dispersion.

The protein profiles of the pulse globulin fractions were characterized by sodium dodecyl sulfate–polyacrylamide gel electrophoresis (SDS–PAGE). BBG, KBG and PBG were prepared at a protein concentration of 0.2% (w/w), whereas LG, MBG and PPG were prepared as 0.1% (w/w) protein extract dispersions. For each sample, 45 μL of protein dispersion was mixed with 15 μL of NuPAGE LDS sample buffer and heated in a water bath at 70 °C for 10 min. Subsequently, 15 μL of each prepared sample was loaded onto the gel. BBG, KBG and PBG were separated using 10–20% Tris–glycine gels, whereas LG, MBG and PPG were separated using 4–12% Bis–Tris gels. Electrophoresis was performed using an XCell SureLock Mini-Cell system (Thermo Fisher Scientific, USA) at 200 V for 30 min. The gels were subsequently stained with SimplyBlue SafeStain and imaged using a GS-900 gel scanner (Bio-Rad, USA).

## Solution preparation

Protein solutions used in all subsequent experiments were prepared by dissolving the protein extracts in 20 mM phosphate buffer (pH 7.0). The solutions were allowed to hydrate and dissolve for at least 4 h and were subsequently passed through a 0.22 μm filter to remove insoluble material.

## Particle size and zeta potential

Particle size distributions and zeta potentials were measured using a Zetasizer Nano ZS (Malvern Instruments, UK) at a protein concentration of 0.01% (w/w). Particle size distributions were determined by dynamic light scattering (DLS). The refractive indices of the proteins and aqueous phase were set to 1.45 and 1.33, respectively. All measurements were performed at least in triplicate.

## Surface hydrophobicity

Surface hydrophobicity was determined using 8-anilino-1-naphthalenesulfonic acid ammonium salt (ANSA) as a fluorescent probe[45]. Protein dispersions were prepared at concentrations ranging from 0.005% to 0.03% (w/w). Each protein dispersion (3 mL) was mixed with 25 μL of 8 mM ANSA solution and incubated in the dark for 1 h. Fluorescence intensity was measured using a spectro fluorophotometer (RF-6000, Shimadzu, Japan) at excitation and emission wavelengths of 390 and 470 nm, respectively. Surface hydrophobicity was quantified as the slope of fluorescence intensity versus protein concentration. Measurements were performed in duplicate, and the resulting slopes were normalized to the highest slope among all samples to obtain relative surface hydrophobicity values.

## Preparation of Langmuir–Blodgett films and AFM imaging

Langmuir–Blodgett (LB) films were prepared using a Langmuir trough (KSV NIMA, Biolin Scientific Oy, Finland) equipped with a platinum Wilhelmy plate (20 mm perimeter and 10 mm height), following our previously reported procedure with modifications[16]. The trough was filled with 200 ml of 20 mM phosphate buffer (pH 7.0), after which a freshly cleaved mica substrate (Highest Grade V1 Mica, Ted Pella, USA) was immersed vertically in the subphase. Protein solutions (0.1 wt% protein) were injected into the subphase at the bottom of the trough. The volume added for each protein was predetermined experimentally such that the target surface pressure was reached after the interfacial area decreased below 100 $cm^2$, thereby promoting the formation of a uniform interfacial film. The proteins were allowed to adsorb at the air–water interface for 3 h before compression. The interface was then compressed by moving the Teflon barriers at 5 mm $min^{-1}$ until the designated surface pressure was reached. Depending on the sample and experiment, target surface pressures of 12, 13, 17, 22 or 23 mN/m were used. For experiments examining the effect of surface pressure, the mica substrates were withdrawn from the subphase within 3 min after the target surface pressure was reached. For experiments examining interfacial structural evolution at a fixed surface pressure, the interface was maintained at the target surface pressure for either less than 3 min, 1 h or 2 h before withdrawal. During deposition, the mica substrate was withdrawn vertically at 1 mm $min^{-1}$ while the target surface pressure was maintained by continuous adjustment of the Teflon barriers. Two independently prepared LB films were obtained for each experimental condition. The deposited films were dried in a desiccator for at least 2 days before AFM imaging.

The LB films were imaged using an atomic force microscope (AFM, NanoWizard 4XP NanoScience, Bruker Nano GmbH, Germany) operated in PeakForce Tapping mode. Imaging was performed using a PEAKFORCE-HIRS-F-A cantilever (Bruker Nano GmbH) with a nominal tip radius of 1 nm and a nominal spring constant of 0.42 N $m^{-1}$. Images were acquired over scan areas of 2 × 2 $\mu m^2$ and 0.35 × 0.35 $\mu m^2$ at a resolution of 512 × 512 pixels and a line rate of 1.7 Hz. For each LB film, two distinct regions were imaged to account for spatial variations in surface morphology.

## AFM image analysis

All AFM images were initially processed using JPK Data Processing software (Bruker Nano GmbH), and height images were plane-leveled in Gwyddion. Each AFM image was analyzed independently, and the resulting parameters were summarized as the mean and standard deviation across at least three images for each sample.

The apparent high-phase area fraction was quantified from the AFM height images using an image-specific height threshold. For each image, the low-phase reference height ($h_{\text{low}}$) was defined as the median height of the lowest 20% of pixels, whereas the high-phase reference height ($h_{\text{high}}$) was defined as the median height of the highest 20% of pixels. The segmentation threshold was defined as the midpoint between these two reference heights:

$$h_{\text{threshold}} = h_{\text{low}} + 0.5 \times \left(h_{\text{high}} - h_{\text{low}}\right) \tag{1}$$

Pixels with heights above this threshold were classified as belonging to the apparent high-height phase. The apparent protein-rich area fraction was calculated as:

$$\text{Apparent protein-rich area fraction (\%)} = \frac{N_{\text{high}}}{N_{\text{total}}} \times 100\% \tag{2}$$

where $N_{\text{high}}$ is the number of pixels above the segmentation threshold and $N_{\text{total}}$ is the total number of valid pixels.

Power spectral density (PSD) analysis was performed to quantify the lateral length-scale distribution of surface height heterogeneity[46]. Each height image was mean-centered by subtracting the mean height from all pixel values, followed by the application of a two-dimensional Hann window to minimize edge-related artifacts. A two-dimensional fast Fourier transform was then applied, and the two-dimensional PSD was calculated as:

$$\text{PSD}(q_x, q_y) = \frac{|F(q_x, q_y)|^2}{N^2} \tag{3}$$

where $F(q_x, q_y)$ is the two-dimensional Fourier transform of the processed height image and $N$ is the total number of pixels.

The spatial-frequency coordinates were converted to scattering-vector-like coordinates according to:

$$q_x = 2\pi f_x \tag{4}$$

$$q_y = 2\pi f_y \tag{5}$$

$$q = \sqrt{q_x^2 + q_y^2} \tag{6}$$

where $f_x$ and $f_y$ are the spatial frequencies in the x and y directions, respectively. The corresponding real-space lateral length scale was calculated as:

$$L = \frac{2\pi}{q} \tag{7}$$

The two-dimensional PSD was divided into 180 equally spaced radial $q$ bins, and the integrated PSD power was calculated for each bin. PSD-derived length scales were analyzed within a fixed range of 30–650 nm for all images. The median PSD length scale ($L_{50}$) was defined as the lateral length scale at which the cumulative integrated PSD power, calculated in order of increasing lateral length scale, reached 50% of the total integrated power within this range.

Network morphology was further analyzed for BBG, KBG, and PBG at different surface pressures and during interfacial aging at a constant surface pressure of 12 mN/m. These samples exhibited strand-like high-height structures that could be represented as skeletonized networks. AFM height matrices were exported from Gwyddion as ASCII text files and analyzed in Fiji/ImageJ.

For each AFM image, high-height structures were segmented from the lower-height background using Otsu automatic thresholding applied directly to the 32-bit height data[47]. The resulting threshold was used to generate a binary mask, with high-height structures designated as the foreground. The binary masks were skeletonized using the Skeletonize (2D/3D) plugin in Fiji. Skeleton topology was subsequently quantified using the Analyze Skeleton plugin without cycle or endpoint pruning[48]. The total skeleton length was calculated as the sum of all individual branch lengths, and the skeleton length density was calculated as:

$$\text{Skeleton length density} = \frac{\text{Total skeleton length}}{\text{Image area}} \tag{8}$$

Junction density was calculated as:

$$\text{Junction density} = \frac{\text{Number of junctions}}{\text{Image area}} \tag{9}$$

The apparent local width of the segmented network structures was estimated using a 32-bit Euclidean distance map generated from the binary mask. At each skeleton pixel, including junction pixels, the local apparent width was calculated as twice the Euclidean distance to the nearest background pixel:

$$\text{Apparent width} = 2r_{\text{EDM}} \times \Delta x \tag{10}$$

where $r_{\text{EDM}}$ is the Euclidean distance-map value in pixels, and $\Delta x$ is the pixel size. The median apparent network width was calculated as the median of the local width values across all skeleton pixels within each image.

To quantify the apparent lateral particle size, AFM images were first segmented using the Pixel Classification workflow in Ilastik to identify protein particles and aggregates with clearly distinguishable boundaries. The segmented objects were then analyzed in Fiji/ImageJ, and their Feret diameter was determined as the maximum distance between two parallel tangents to the two-dimensional object boundary. Feret-diameter distributions were generated using a fixed bin width of 5 nm for all images. Objects with an area smaller than 4 $\text{pixels}^2$ were excluded from the analysis.

## GISAXS measurements

Grazing-incidence small-angle X-ray scattering (GISAXS) measurements were performed at the ID10-SURF beamline of the European Synchrotron Radiation Facility (ESRF, Grenoble, France)[49]. The beamline was equipped with a sealed Langmuir trough ($170 \times 438 \times 3\ \text{mm}^3$) containing a single movable barrier and a Wilhelmy balance (Surface Pressure Sensor Model PS4, Nima Technology Ltd) for monitoring surface pressure (Supplementary Fig. 4a). The trough was filled with 20 mM phosphate buffer (pH 7.0), and protein solutions (0.1 wt%) were injected into the subphase through the bottom of the trough. The amount of protein added was predetermined experimentally to ensure that the surface pressure reached at least 23 mN/m during subsequent compression.

Following 1 h of adsorption, the air–water interface was compressed using the movable barrier at 15 mm $min^{-1}$ while GISAXS patterns were continuously acquired with an exposure time of 1 s per frame. The evolution of surface pressure during compression is shown in Supplementary Fig. 3. Measurements were performed under a helium atmosphere at 20 °C. The monochromatic X-ray beam had an energy of 8.07 keV (wavelength 1.536 Å) and an incident angle of 0.12°. Scattered X-rays were recorded using an EIGER2 CdTe 4M area detector (Dectris) positioned 4.12 m from the sample.

## GISAXS analysis

The coordinate system for the GISAXS geometry was defined with the x-axis parallel to the incident X-ray beam, the x-y plane parallel to the sample surface, and the z-axis perpendicular to the interface, as illustrated in Supplementary Fig. 4a. Scattered X-rays were recorded on a two-dimensional (2D) detector and converted into reciprocal-space coordinates. The scattering vector was defined as the difference between the scattered wavevector and the incident wavevector. Scattering intensities are presented as a function of the in-plane and out-of-plane components, $q_y$ and $q_z$, respectively (Supplementary Fig. 4). The 2D detector images were normalized for exposure time, filter transmission, and variations in incident-beam intensity and photon flux.

To visualize the evolution of the lateral scattering intensity during interfacial compression, including the low-$q$ region unobstructed by the beamstop, a 100-pixel-wide horizontal band centered at $q_z=0.045$ $Å^{-1}$ was extracted from each frame. The intensity profile as a function of $q_y$ was calculated by averaging the scattering intensity across this band. The first five frames were used to define an empirical background profile. For each subsequent frame, the measured intensity was divided by the mean intensity of the corresponding $q_y$ position in the five background frames, and the logarithm of this ratio was calculated to visualize changes relative to the initial background. The resulting profiles over $q_y$=−0.04 to 0.04 $Å^{-1}$ and surface pressures from 0 to 23 mN/m were displayed as a two-dimensional heat map.

Scattering simulations and model fitting were performed in Python using BornAgain. The analysis was based on the one-dimensional linecut and stepwise fitting strategy described by Jung et al[50]. A helium/water interface model was first fitted to describe the background scattering in the absence of protein-associated structures. The remaining scattering contribution was subsequently analyzed using a phenomenological anisotropic broken power-law model to characterize the protein-associated scattering features. The fitting procedure was applied independently to all frames. Detailed descriptions of the model definitions, fitting procedures, and parameter constraints are provided in the Supplementary Note 3.

## Temperature-dependent adsorption dynamics and relaxation modeling

The adsorption behavior of pulse proteins at the air–water interface was measured using an automated drop tensiometer (TRACKER, TECLIS Instruments, France) at 5, 10, 20, 30, 40, 50 and 60 °C for 10800 s. The sample temperature was controlled using an external circulating water bath connected to the thermostatic jacket of the sample cuvette. The air–water interface was created by generating a rising air bubble with a surface area of 12 $mm^2$ in the protein solution (0.1%, w/w) using a curved 18-gauge (G18) needle. Measurements were performed at least in duplicate for each protein at each temperature.

The surface tension ($\gamma$) was calculated by the instrument software according to the Young–Laplace equation. Surface pressure ($\pi$) was then calculated as:

$$\pi(t) = \gamma_0 - \gamma(t) \tag{11}$$

where $\gamma_0$ is the surface tension of the clean air–water interface at the corresponding temperature, calculated using the reference correlation recommended by the International Association for the Properties of Water and Steam[51], and $\gamma(t)$ is the surface tension at time $t$.

To characterize the adsorption kinetics of pulse proteins, we developed a dual-mode model describing the evolution of surface pressure over time. The fitting procedure is illustrated in Supplementary Fig. 12. The adsorption process was divided into two stages. During the initial diffusion-controlled stage, surface pressure ($\pi$) was assumed to increase linearly with the square root of adsorption time ($t$)[5]:

$$\pi(t) = k_d\sqrt{t} + c \tag{12}$$

where $k_d$ is the apparent diffusion-controlled adsorption rate parameter and $c$ is the intercept. The critical time, $t_c$, was defined as the end of this regime and assumed to mark the onset of structural arrest resulting from protein self-assembly at the interface. For each protein and temperature, $t_c$ was identified from the deviation of the surface pressure curve from the initial linear relationship between π and $\sqrt{t}$.

Beyond $t_c$, the adsorption process was assumed to be governed primarily by the relaxation of the arrested structure, described using a dual-mode model incorporating α- and β-relaxation[32]:

$$\pi(t) = \pi_c + b\left[1 - e^{-\left[\frac{t-t_c}{\tau_\beta}\right]^{n_\beta}}\right] + a\left[1 - e^{-\left[\frac{t-t_c}{\tau_\alpha}\right]^{n_\alpha}}\right],\ t \geq t_c \tag{13}$$

where $\pi_c$ is the surface pressure at $t_c$, which was obtained by interpolation of the smoothed experimental curve at $t_c$. $a$ and $b$ are the amplitudes of α- and β-relaxation, respectively, $\tau_\alpha$ and $\tau_\beta$ are their characteristic relaxation times, and $n_\alpha$ and $n_\beta$ are the corresponding exponents.

The temperature dependence of β-relaxation was described using the Arrhenius equation[19]:

$$\tau_\beta = \tau_{\beta,0}\exp\left[\frac{E_{\text{act}}}{RT}\right] \tag{14}$$

where $\tau_{\beta,0}$ is the pre-exponential factor, $E_{\text{act}}$ is the apparent activation energy of β-relaxation, $R$ is the universal gas constant and $T$ is the absolute temperature.

The temperature dependence of α-relaxation was described using the Vogel–Fulcher–Tammann (VFT) equation[52]:

$$\tau_{\alpha} = \tau_{\alpha,0} \exp\left[\frac{B}{T - T_0}\right] \tag{15}$$

where $\tau_{\alpha,0}$ is the pre-exponential factor, $B$ is a parameter characterizing the temperature sensitivity of relaxation with units of Kelvin, and $T_0$ is the Vogel temperature, representing the extrapolated temperature at which the relaxation time diverges according to the VFT model.

The mean adsorption curves of each protein were smoothed using a centered seven-point moving average. After fitting the initial diffusion-controlled stage using Eq. (12), the data beyond $t_c$ were jointly fitted across temperatures using Eqs. (13–15 with temperature-specific relaxation amplitudes, relaxation times and exponents. The temperature dependence of the relaxation times was regularized according to the Arrhenius and VFT relationships in Eqs. (14) and (15), respectively.

To account for differences in data-point density along the logarithmic time axis, each post-$t_c$ data point was assigned a weight based on its local spacing in logarithmic elapsed time, where the elapsed time was defined as the time since the onset of the relaxation regime $(t - t_c)$.The weights were normalized separately for each temperature. The data-fitting loss was calculated as:

$$D = \frac{1}{N_T} \sum_{j=1}^{N_T} \frac{\sum_{i=1}^{n_j} w_{ji}\left[y_{ji} - f\left(t_{ji}; \boldsymbol{\theta}_j\right)\right]^2}{s_j^2 + \varepsilon} \tag{16}$$

where $N_T$ is the number of fitted temperatures, $n_j$ is the number of post- $t_c$ points at temperature $j$, $y_{ji}$ is the smoothed mean surface pressure, $\boldsymbol{\theta}_j$ denotes the vector of relaxation parameters for temperature $j$, and $f\left(t_{ji}; \boldsymbol{\theta}_j\right)$ is the model prediction. For data points after $t_c$, the weights were calculated as:

$$w_{ji} = \frac{\left(\Delta u_{ji}\right)^{p_j}}{\sum_{\ell:\, t_{j\ell} > t_{c,j}} \left(\Delta u_{j\ell}\right)^{p_j}}, \quad u_{ji} = \ln\left(t_{ji} - t_{c,j}\right), \tag{17}$$

where $\Delta u_{ji}$ is the local spacing along the logarithmic elapsed-time axis. For interior points, this spacing was calculated as $\left(u_{j,i+1} - u_{j,i-1}\right)/2$; the first and last positive-time points used the spacing to their nearest neighbor. The point at $t = t_c$ received zero weight. The weighting exponent $p_j$ controlled the relative emphasis on sparsely sampled regions along the logarithmic elapsed-time axis. The variance used for normalization was:

$$s_j^2 = \frac{1}{n_j} \sum_{i=1}^{n_j} \left(y_{ji} - \overline{y}_j\right)^2 \tag{18}$$

where $n_j$ is the total number of post-$t_c$ points, and $\overline{y}_j$ is the mean surface pressure of the fitted time series at temperature $j$. A small constant, $\varepsilon = 10^{-8}$, was included for numerical stability.

The relaxation amplitudes were determined by weighted non-negative least squares, while the relaxation times and exponents were optimized using a multi-start Nelder–Mead algorithm followed by temperature-specific and joint refinement[53]. The objective function combined the variance-normalized data-fitting loss with regularization terms penalizing deviations of the relaxation times from the prescribed Arrhenius and VFT temperature dependencies, as well as penalty terms for violations of parameter constraints. Following joint optimization, the temperature dependence of the fitted relaxation times was characterized using the respective Arrhenius and VFT equations in logarithmic relaxation-time space. The parameter ranges, fitting constraints and weighting settings are summarized in Supplementary Table 2. Goodness of fit was assessed using the coefficient of determination ($R^2$) and root mean square error (RMSE).

## Statistical analysis

Statistical analyses were performed in both IBM SPSS Software (30.0.0.0) and Python using SciPy and Pingouin. Normality and homogeneity of variance were assessed using the Shapiro–Wilk and Levene’s tests, respectively. Comparisons were done by one-way analysis of variance followed by Tukey’s honestly significant difference test when variances were equal, or Welch’s ANOVA followed by the Games–Howell test when variances were unequal. For AFM-derived morphological parameters of LG, MBG and PPG, comparisons between two surface pressures (13 and 23 mN/m) were performed using two-sided independent-samples Student’s t-tests or Welch’s t-tests, depending on variance homogeneity. Unless otherwise specified, data are presented as mean ± s.d., and $P < 0.05$ was considered statistically significant.

## Use of artificial intelligence

ChatGPT (OpenAI) was used to assist in writing and refining data analysis scripts. All AI-assisted code was reviewed, verified and revised by the authors as necessary. The authors take full responsibility for the accuracy and integrity of the analyses and the content of this publication.

# References

1 Yang, J. *et al.* Plant protein aggregates induced by extraction and fractionation processes: Impact on techno-functional properties. *Food Hydrocolloids* **155**, 110223 (2024). https://doi.org/10.1016/j.foodhyd.2024.110223

2 Grossmann, L. & Weiss, J. Alternative Protein Sources as Technofunctional Food Ingredients. *Annual Review of Food Science and Technology* **12**, 93–117 (2021). https://doi.org/10.1146/annurev-food-062520-093642

3 Amagliani, L., Silva, J. V. C., Saffon, M. & Dombrowski, J. On the foaming properties of plant proteins: Current status and future opportunities. *Trends in Food Science & Technology* **118**, 261–272 (2021). https://doi.org/10.1016/j.tifs.2021.10.001

4 McClements, D. J. & Grossmann, L. Next-Generation Plant-Based Foods: Challenges and Opportunities. *Annual Review of Food Science and Technology* **15**, 79–101 (2024). https://doi.org/10.1146/annurev-food-072023-034414

5 Graham, D. E. & Phillips, M. C. Proteins at liquid interfaces: I. Kinetics of adsorption and surface denaturation. *Journal of Colloid and Interface Science* **70**, 403–414 (1979). https://doi.org/10.1016/0021-9797(79)90048-1

6 Zhou, B., Tobin, J. T., Drusch, S. & Hogan, S. A. Interfacial properties of milk proteins: A review. *Advances in Colloid and Interface Science* **295**, 102347 (2021). https://doi.org/10.1016/j.cis.2020.102347

7 Wierenga, P. A., Egmond, M. R., Voragen, A. G. J. & de Jongh, H. H. J. The adsorption and unfolding kinetics determines the folding state of proteins at the air–water interface and thereby the equation of state. *Journal of Colloid and Interface Science* **299**, 850–857 (2006). https://doi.org/10.1016/j.jcis.2006.03.016

8 Damodaran, S. & Razumovsky, L. in *Functional Properties of Proteins and Lipids* Vol. 708 (eds John R. Whitaker *et al.*) 0 (American Chemical Society, 1998).

9 Zhang, X. *et al.* Plant protein-based emulsifiers: Mechanisms, techniques for emulsification enhancement and applications. *Food Hydrocolloids* **144**, 109008 (2023). https://doi.org/10.1016/j.foodhyd.2023.109008

10 Akharume, F. U., Aluko, R. E. & Adedeji, A. A. Modification of plant proteins for improved functionality: A review. *Comprehensive Reviews in Food Science and Food Safety* **20**, 198–224 (2021). https://doi.org/10.1111/1541-4337.12688

11 Vogelsang-O’Dwyer, M., Sahin, A. W., Arendt, E. K. & Zannini, E. Enzymatic Hydrolysis of Pulse Proteins as a Tool to Improve Techno-Functional Properties. *Foods* **11**, 1307 (2022).

12 Sagis, L. M. C. *et al.* Dynamic heterogeneity in complex interfaces of soft interface-dominated materials. *Scientific Reports* **9**, 2938 (2019). https://doi.org/10.1038/s41598-019-39761-7

13 Ma, X., Habibi, M. & Sagis, L. M. C. Interfacial and foaming properties of soluble lupin protein isolates: Effect of pH. *Food Hydrocolloids* **155**, 110228 (2024). https://doi.org/10.1016/j.foodhyd.2024.110228

14 de Groot, A., Sagis, L. M. C. & Yang, J. White asparagus stem proteins, from waste to interface stabilizer in food foams. *Food Hydrocolloids* **146**, 109218 (2024). https://doi.org/10.1016/j.foodhyd.2023.109218

15 Shen, P., Peng, J., Sagis, L. M. C. & Landman, J. Molecular, interfacial and foaming properties of pulse proteins. *Food Hydrocolloids* **156**, 110313 (2024). https://doi.org/10.1016/j.foodhyd.2024.110313

16 Shen, P., Ha, S. M. L., Peng, J., Landman, J. & Sagis, L. M. C. Role of pulse globulins and albumins in air-water interface and foam stabilization. *Food Hydrocolloids* **160**, 110792 (2025). https://doi.org/10.1016/j.foodhyd.2024.110792

17 Ma, X. *et al.* Rubisco at interfaces I: Conformational flexibility enhances air-water interface and foam stabilization. *Food Hydrocolloids* **160**, 110783 (2025). https://doi.org/10.1016/j.foodhyd.2024.110783

18 Cangialosi, D. Physical aging and vitrification in polymers and other glasses: Complex behavior and size effects. *Journal of Polymer Science* **62**, 1952–1974 (2024). https://doi.org/10.1002/pol.20230850

19 Johari, G. P. & Goldstein, M. Viscous Liquids and the Glass Transition. II. Secondary Relaxations in Glasses of Rigid Molecules. *The Journal of Chemical Physics* **53**, 2372–2388 (1970). https://doi.org/10.1063/1.1674335

20 Rault, J. Origin of the Vogel–Fulcher–Tammann law in glass-forming materials: the α–β bifurcation. *Journal of Non-Crystalline Solids* **271**, 177–217 (2000). https://doi.org/10.1016/S0022-3093(00)00099-5

21 Boonkor, P., Landman, J., Gamonpilas, C. & Sagis, L. M. C. Interfacial and foam-stabilizing properties of Mung bean and Pigeon pea proteins obtained from wet conventional extraction. *Food Hydrocolloids* **178**, 112681 (2026). https://doi.org/10.1016/j.foodhyd.2026.112681

22 Cabral, J. T., Higgins, J. S., McLeish, T. C. B., Strausser, S. & Magonov, S. N. Bulk Spinodal Decomposition Studied by Atomic Force Microscopy and Light Scattering. *Macromolecules* **34**, 3748–3756 (2001). https://doi.org/10.1021/ma0017743

23 Fernández-Rico, C., Sai, T., Sicher, A., Style, R. W. & Dufresne, E. R. Putting the Squeeze on Phase Separation. *JACS Au* **2**, 66–73 (2022). https://doi.org/10.1021/jacsau.1c00443

24 Sato, G., Nishitsuji, S. & Kumaki, J. Two-Dimensional Phase Separation of a Poly(methyl methacrylate)/Poly(l-lactide) Mixed Langmuir Monolayer via a Spinodal

Decomposition Mechanism. *The Journal of Physical Chemistry B* **117**, 9067–9072 (2013). https://doi.org/10.1021/jp403195g

25 Buljan, M. *et al.* Grazing-incidence small-angle X-ray scattering: application to the study of quantum dot lattices. *Acta Crystallogr A* **68**, 124–138 (2012). https://doi.org/10.1107/s0108767311040104

26 Pospelov, G. *et al.* BornAgain: software for simulating and fitting grazing-incidence small-angle scattering. *Journal of Applied Crystallography* **53**, 262–276 (2020). https://doi.org/10.1107/S1600576719016789

27 Kim, A. Y., Hauch, K. D., Berg, J. C., Martin, J. E. & Anderson, R. A. Linear chains and chain-like fractals from electrostatic heteroaggregation. *Journal of Colloid and Interface Science* **260**, 149–159 (2003). https://doi.org/10.1016/S0021-9797(03)00033-X

28 Lenz, S. *et al.* Global scattering functions: a tool for grazing incidence small angle X-ray scattering (GISAXS) data analysis of low correlated lateral structures. *Eur. Phys. J. Appl. Phys.* **51**, 10601 (2010).

29 Vu, P. N. H. *et al.* Revealing nanoscale sorption mechanisms of gases in a highly porous silica aerogel. *Journal of Applied Crystallography* **57**, 1311–1322 (2024). https://doi.org/10.1107/S1600576724006794

30 Huang, Y.-C. *et al.* Insight into Evolution, Processing and Performance of Multi-length-scale Structures in Planar Heterojunction Perovskite Solar Cells. *Scientific Reports* **5**, 13657 (2015). https://doi.org/10.1038/srep13657

31 Juraić, K. *et al.* Surface Morphology of Textured Transparent Conductive Oxide Thin Film Seen by Various Probes: Visible Light, X-rays, Electron Scattering and Contact Probe. *Materials* **15**, 4814 (2022).

32 van Megen, W. & Underwood, S. M. Glass transition in colloidal hard spheres: Mode-coupling theory analysis. *Physical Review Letters* **70**, 2766–2769 (1993). https://doi.org/10.1103/PhysRevLett.70.2766

33 Khodadadi, S. & Sokolov, A. P. Protein dynamics: from rattling in a cage to structural relaxation. *Soft Matter* **11**, 4984–4998 (2015). https://doi.org/10.1039/c5sm00636h

34 Cipelletti, L., Manley, S., Ball, R. C. & Weitz, D. A. Universal Aging Features in the Restructuring of Fractal Colloidal Gels. *Physical Review Letters* **84**, 2275–2278 (2000). https://doi.org/10.1103/PhysRevLett.84.2275

35 Bouchaud, J. P. & Pitard, E. Anomalous dynamical light scattering in soft glassy gels. *Eur Phys J E Soft Matter* **9**, 287–291 (2002). https://doi.org/10.1140/epje/i2002-10075-3

36 Boire, A. *et al.* Soft-Matter Approaches for Controlling Food Protein Interactions and Assembly. *Annual Review of Food Science and Technology* **10**, 521–539 (2019). https://doi.org/10.1146/annurev-food-032818-121907

37 Wierenga, P. A. & Gruppen, H. New views on foams from protein solutions. *Current Opinion in Colloid & Interface Science* **15**, 365–373 (2010). https://doi.org/10.1016/j.cocis.2010.05.017

38 Holderer, O. *et al.* Dynamic Interfacial Architectures: Cruciferin-Stabilized Oil/Water Interfaces for Sustainable Emulsions. *Advanced Materials Interfaces* **12**, e00368 (2025). https://doi.org/10.1002/admi.202500368

39 López-Pedrouso, M. *et al.* In-depth characterization of the phaseolin protein diversity of common bean (Phaseolus vulgaris L.) based on two-dimensional electrophoresis and mass spectrometry. (2012).

40 Kimura, A. *et al.* Carbohydrate Moieties Contribute Significantly to the Physicochemical Properties of French Bean 7S Globulin Phaseolin. *Journal of*

*Agricultural and Food Chemistry* **58**, 2923–2930 (2010). https://doi.org/10.1021/jf9042997

41 Friso, G. & van Wijk, K. J. Posttranslational Protein Modifications in Plant Metabolism. *Plant Physiology* **169**, 1469–1487 (2015). https://doi.org/10.1104/pp.15.01378

42 Millar, A. H. *et al.* The Scope, Functions, and Dynamics of Posttranslational Protein Modifications. *Annual Review of Plant Biology* **70**, 119–151 (2019). https://doi.org/10.1146/annurev-arplant-050718-100211

43 Matamoros, M. A. & Becana, M. Molecular responses of legumes to abiotic stress: post-translational modifications of proteins and redox signaling. *Journal of Experimental Botany* **72**, 5876–5892 (2021). https://doi.org/10.1093/jxb/erab008

44 Sosulski, F. W. & Imafidon, G. I. Amino acid composition and nitrogen-to-protein conversion factors for animal and plant foods. *Journal of Agricultural and Food Chemistry* **38**, 1351–1356 (2002). https://doi.org/10.1021/jf00096a011

45 Yang, J. *et al.* Oil-water interface and emulsion stabilising properties of rapeseed proteins napin and cruciferin studied by nonlinear surface rheology. *Journal of Colloid and Interface Science* **662**, 192–207 (2024). https://doi.org/10.1016/j.jcis.2024.02.030

46 Jacobs, T. D. B., Junge, T. & Pastewka, L. Quantitative characterization of surface topography using spectral analysis. *Surface Topography: Metrology and Properties* **5**, 013001 (2017). https://doi.org/10.1088/2051-672X/aa51f8

47 Otsu, N. A Threshold Selection Method from Gray-Level Histograms. *IEEE Transactions on Systems, Man, and Cybernetics* **9**, 62–66 (1979). https://doi.org/10.1109/TSMC.1979.4310076

48 Arganda-Carreras, I., Fernández-González, R., Muñoz-Barrutia, A. & Ortiz-De-Solorzano, C. 3D reconstruction of histological sections: Application to mammary gland tissue. *Microscopy Research and Technique* **73**, 1019–1029 (2010). https://doi.org/10.1002/jemt.20829

49 Smilgies, D.-M., Boudet, N., Struth, B. & Konovalov, O. Troika II: a versatile beamline for the study of liquid and solid interfaces. *Journal of Synchrotron Radiation* **12**, 329–339 (2005). https://doi.org/10.1107/S0909049505000361

50 Jung, F. A. & Papadakis, C. M. Strategy to simulate and fit 2D grazing-incidence small-angle X-ray scattering patterns of nanostructured thin films. *J Appl Crystallogr* **56**, 1330–1347 (2023). https://doi.org/10.1107/s1600576723006520

51 International Association for the Properties of Water and Steam. Revised Release on Surface Tension of Ordinary Water Substance. Report No. IAPWS R1-76(2014), (International Association for the Properties of Water and Steam, 2014).

52 Novikov, V. N. & Sokolov, A. P. Temperature Dependence of Structural Relaxation in Glass-Forming Liquids and Polymers. *Entropy* **24**, 1101 (2022).

53 Nelder, J. A. & Mead, R. A Simplex Method for Function Minimization. *The Computer Journal* **7**, 308–313 (1965). https://doi.org/10.1093/comjnl/7.4.308

## Supplementary Note 1: Compositions of extracted pulse protein samples

Pulse seeds typically contain 20–30% protein on a dry weight basis. Globulins are the predominant protein fraction, accounting for approximately 70–80% of total seed proteins[1]. Based on their sedimentation coefficients (S, Svedberg units), vicilin (7S) and legumin (11S) are the two major types of globulins. Vicilin typically forms a trimer with a molecular weight (MW) of 150–190 kDa, consisting of three subunits of 50–70 kDa each. These subunits are primarily associated through noncovalent electrostatic and hydrophobic interactions[2]. Legumin is a hexameric protein with an MW of 300–400 kDa. Each legumin subunit consists of a heavy acidic α-chain of approximately 40 kDa and a light basic β-chain of approximately 20 kDa, linked by a disulfide bond. The six subunits further assemble into a hexamer through noncovalent interactions[2].

**Supplementary Table 1. Protein content and solubility.** Data for BBG, KBG and PBG were obtained from a related manuscript currently under review; data for LG was previously reported in Ref. 3; data for MBG and PPG were previously reported in Ref. 4.

| | Protein content (%) | Protein solubility (%) |
|---|---|---|
| BBG | 72.6 ± 2.7 | 68.6 ± 2.4 |
| KBG | 71.5 ± 0.5 | 78.0 ± 0.9 |
| PBG | 68.6 ± 0.3 | 88.3 ± 2.6 |
| LG | 88.6 ± 0.7 | 92.0 ± 2.0 |
| MBG | 80.1 ± 0.7 | 97.3 ± 0.2 |
| PPG | 78.4 ± 1.2 | 86.1 ± 0.4 |

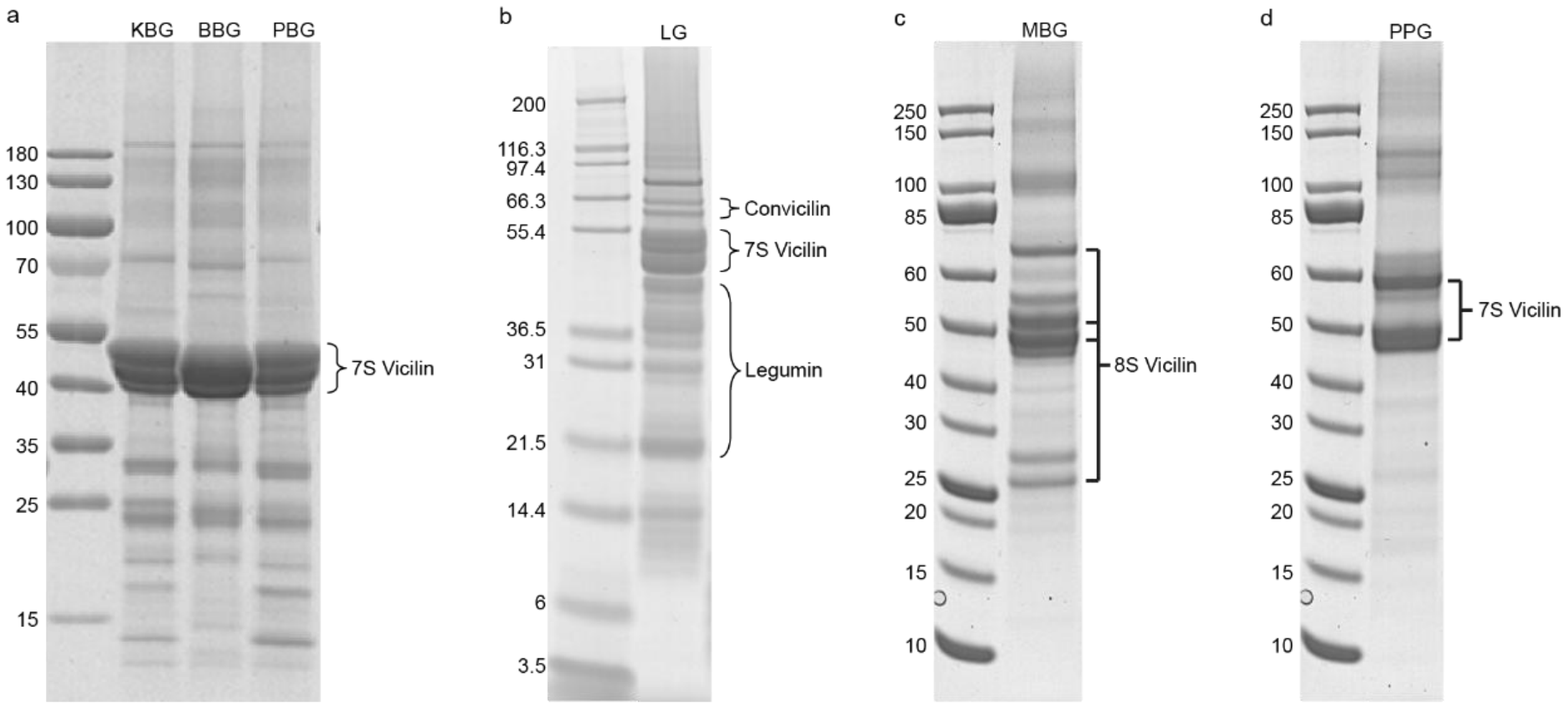

**Supplementary Fig. 1: SDS–PAGE profiles and major protein components of pulse proteins.** SDS–PAGE profiles of **a,** BBG, KBG and PBG; **b,** LG; **c,** MBG; and **d,** PPG. Major protein components are labeled alongside the corresponding bands. The 7S and 8S labels denote protein fractions classified by their sedimentation coefficients. Molecular mass markers are shown to the left of each profile, with values in kilodaltons (kDa). The LG profile was adapted from Ref. 5.

In this study, globulin fractions were extracted from six pulse sources, with protein contents ranging from 68.6% to 88.6%, and protein solubilities ranging from 68.6% to 97.3% (Supplementary Table 1).

The compositions of the extracted pulse proteins are shown in Supplementary Fig. 1. Black turtle bean (BBG), red kidney bean (KBG), and pinto bean (PBG) belong to the same species, common bean (*Phaseolus vulgaris* L.). Phaseolin, a 7S globulin, is the predominant storage protein, accounting for 40–50% of total seed nitrogen, whereas the 11S globulin fraction accounts for only approximately 10%[6,7]. Phaseolin is a vicilin-like glycoprotein that typically consists of three polypeptide subunits with MWs of 40–54 kDa[8]. As shown in Supplementary Fig. 1a, the globulin fractions extracted from BBG, KBG, and PBG exhibited slight differences in their subunit MWs. These differences may arise from variations in the gene sequences encoding the subunit precursors or differences in the number of glycosylation and phosphorylation sites [8].

Lentil (*Lens culinaris* Medik.) seeds contain 23.4–36.4% protein, of which globulins account for approximately 44–70%[9]. Legumin and vicilin represent approximately 21.4% and 15.3% of total cotyledon proteins, respectively[10]. As shown in Supplementary Fig. 1b, the lentil globulin fraction exhibited bands at approximately 32, 42, and 47 kDa, corresponding to the acidic (hydrophilic) polypeptides of legumin, as well as bands at 18–20 kDa, corresponding to its basic (hydrophobic) polypeptides. Its vicilin forms a trimer composed of glycosylated subunits with MWs of approximately 50–60 kDa[11]. A third type of globulin, convicilin, has also been identified in lentils[11,12]. Lentil convicilin subunits have MWs of 63–70 kDa and differ from vicilin primarily by an extended N-terminal region containing additional amino acids, predominantly polar and charged residues[13].

Mung bean (*Vigna radiata* (L.) R. Wilczek.) seeds contain 20–32% protein, with globulins accounting for approximately 60% of total seed proteins[14]. Mung bean globulins are further classified into legumin-type (11S), vicilin-type (8S), and basic-type (7S) globulins. Previous studies have reported subunit MWs of 24 and 40 kDa for 11S globulin, 26, 32, 48, and 60 kDa for 8S globulin, and 16 and 28 kDa for basic 7S globulin[15]. The 8S globulin is the predominant fraction, accounting for approximately 89% of total globulins[13]. Therefore, although the MWs of the major bands observed in Supplementary Fig. 1c do not fully match those reported in the literature, these bands are likely predominantly derived from 8S globulin.

Pigeon pea (*Cajanus cajan* (L.) Millsp.) seeds contain 16.7–26.8% protein, with globulins accounting for approximately 54–60% of total seed proteins[16]. The 7S globulin is the predominant component, accounting for approximately 60%, and previous studies have identified two major subunits with MWs of 64 and 49 kDa. Similarly, our SDS–PAGE analysis revealed two major bands, although their apparent MWs were approximately 59 and 49 kDa.

Despite this slight discrepancy, these bands are likely attributable to the predominant 7S globulin fraction[17].

# Supplementary Note 2: Basic GISAXS analysis

In GISAXS analysis, the scattering vector was defined as the difference between the scattered wavevector and the incident wavevector. Its in-plane and out-of-plane components were calculated as

$$q_y = k \cos(\alpha_{\mathrm{f}}) \sin(\varphi) \tag{1}$$

and

$$q_z = k\,[sin(\alpha_{\mathrm{f}}) + sin(\alpha_{\mathrm{i}})] \tag{2}$$

where $\lambda$ is the X-ray wavelength, $k = 2\pi/\lambda$, $\alpha_{\mathrm{i}}$ and $\alpha_{\mathrm{f}}$ are the incident and exit angles, respectively, and $\varphi$ is the in-plane scattering angle. The GISAXS setup incorporating the Langmuir trough and the corresponding scattering geometry are illustrated in Supplementary Fig. 2a. Following 1 h of protein adsorption, GISAXS measurements were performed during interfacial compression. The surface pressure profiles of the interfaces stabilized by each pulse protein as a function of compression time are shown in Supplementary Fig. 3.

# Supplementary Fig. 2: 2D GISAXS patterns of Langmuir interfaces formed by pulse proteins.

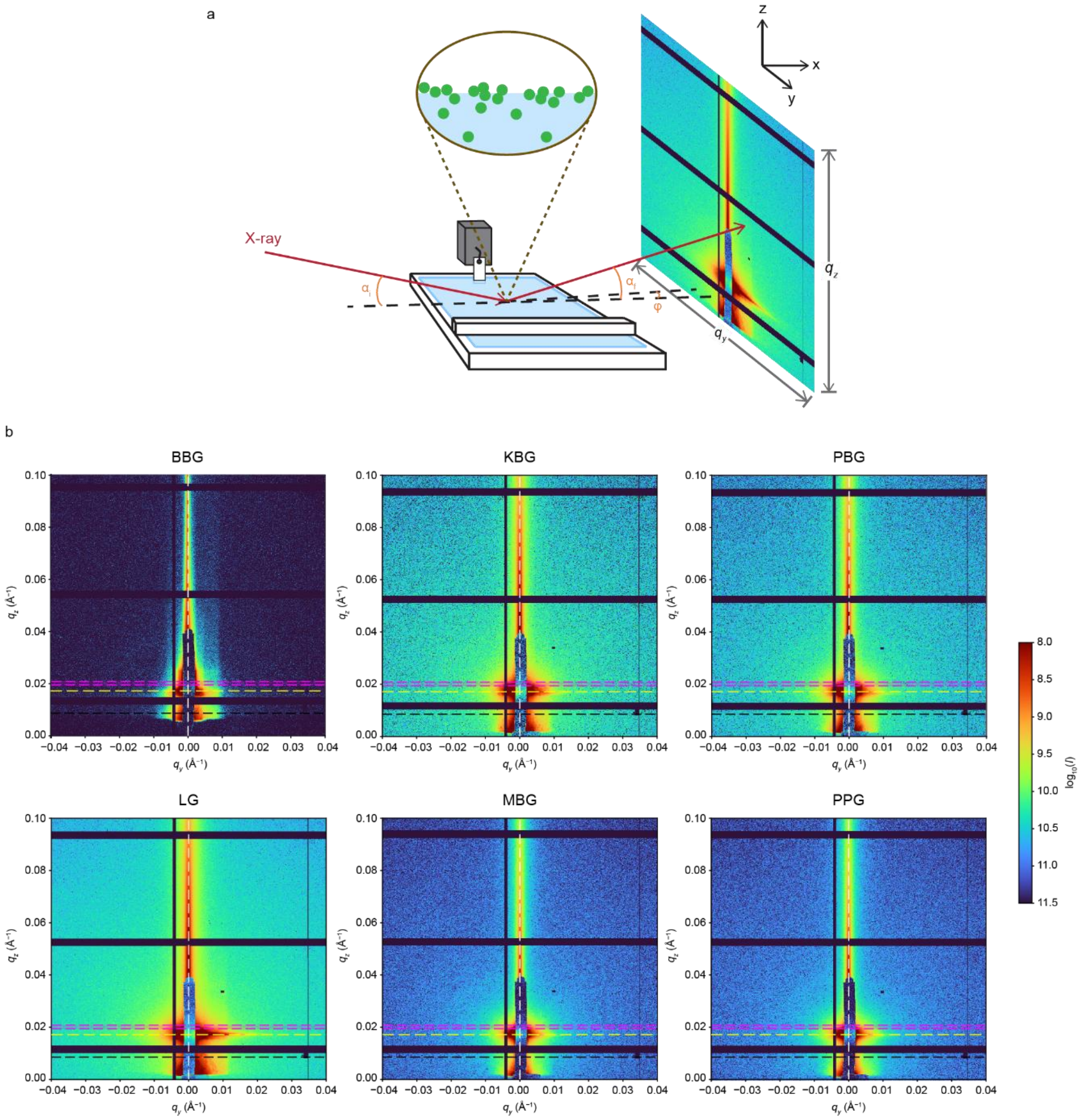

**a.** Experimental setup and GISAXS scattering geometry, adapted from Fig. 2 of Tanaka et al[18]. **b,** 2D GISAXS intensity distributions, $I(q_y, q_z)$, for BBG, KBG, PBG, LG, MBG and PPG at 23 mN/m, respectively. The direct-beam position defines the origin of $q_y$ and $q_z$, with $q_z = 0$ corresponding to the direct beam. The solid black horizontal and vertical regions correspond to gaps between detector modules. The white dashed vertical line indicates $q_y = 0$. The black dashed horizontal line indicates the horizon, corresponding to an exit angle of 0, and the yellow dashed horizontal line indicates the specular-reflection position. The region bounded by the two pink dashed horizontal lines indicates the Yoneda band, defined here as the enhanced scattering region between the protein and water Yoneda peaks.

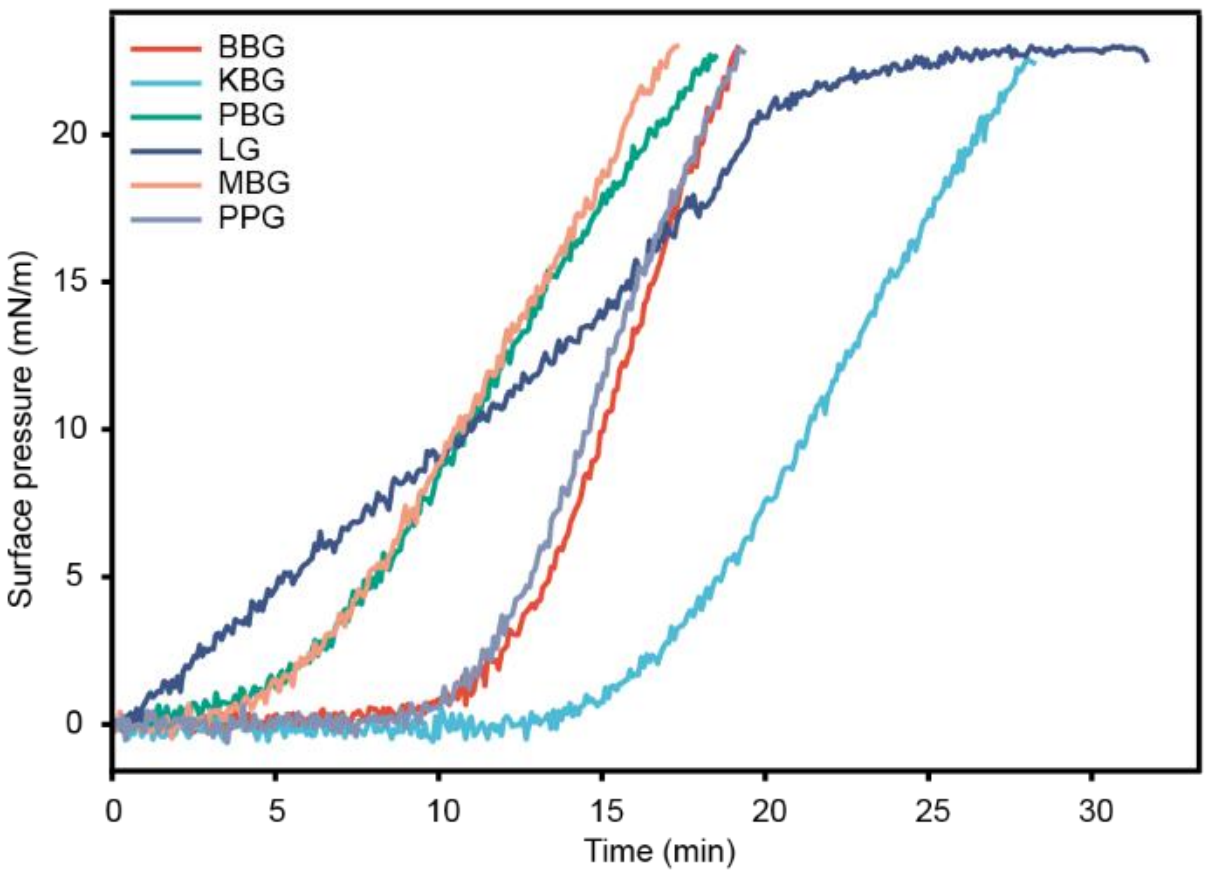

**Supplementary Fig. 3:** Evolution of surface pressure during interfacial compression of pulse protein-formed interfaces in the Langmuir trough during GISAXS measurements.

Supplementary Fig. 2b shows the 2D GISAXS intensity distributions of the six pulse proteins at the air–water interface. The solid black horizontal and vertical regions correspond to gaps between detector modules. Beam stops used to protect the detector from the direct and specular reflected beams were positioned around $q_y = 0$ and $q_z < 0.04$ $Å^{-1}$. Apart from the intense scattering around the direct beam below the horizon, the dominant scattering features in all samples were concentrated near the specular reflection, within the Yoneda band, and along a vertical streak centered at $q_y = 0$. Specular reflection occurs when the exit angle equals the incident angle. The high-intensity streak centered at $q_y = 0$ and extending along $q_z$ is typical of near-specular scattering from a laterally interfacial layer[19]. The Yoneda enhancement arises when the exit angle approaches the critical angle of a material, resulting in a pronounced enhancement of diffuse scattering[20]. Therefore, horizontal cuts through the Yoneda region are commonly used to analyze lateral structural correlations[21,22].

The Yoneda band in this study was defined as the region between the Yoneda peaks of water and the protein-rich layer, determined from their respective critical angles. Electron densities of 0.336 and 0.429 e $Å^{-3}$ were assigned to water and the protein-rich layer, respectively. The latter was estimated from the X-ray scattering length density of common bean phaseolin, modeled as a trimer comprising two P02853 subunits and one X5CQ8 subunit based on proteomics results. Protein sequences were obtained from UniProt, and the calculation was performed using the SLD Calculator in SasView (v6.1.2). These values yielded critical angles of approximately 0.153° and 0.173°, corresponding to Yoneda positions at $q_z \approx 0.0195$ and 0.0210 $Å^{-1}$, respectively, under the experimental scattering geometry.

All of the 2D GISAXS patterns of BBG exhibited a shift of approximately −0.00155 $Å^{-1}$ along the $q_z$ direction between the observed intensity maximum and the theoretically calculated specular-reflection position (Supplementary Fig. 4b). Although the origin of this discrepancy remains unclear, it may be associated with an inaccurate determination of the horizon position during the experiment. Accordingly, the $q_z$ coordinates were corrected based on the observed intensity distribution to align the scattering pattern with the expected specular-reflection position.

# Supplementary Note 3: DWBA based simulation of GISAXS

GISAXS data were analyzed within the distorted-wave Born approximation (DWBA) framework, using BornAgain software package. Following the general strategy described by Jung et al[19], one-dimensional scattering profiles extracted from different regions of the 2D patterns were fitted in two sequential steps. First, a simulated background-scattering model was fitted, followed by a protein interfacial scattering model. The positions of the linecuts used for fitting are shown in Supplementary Fig. 4. For each linecut, the scattering intensity was averaged over the specified pixel width.

**Supplementary Fig. 4: Linecut positions used for GISAXS model fitting.**

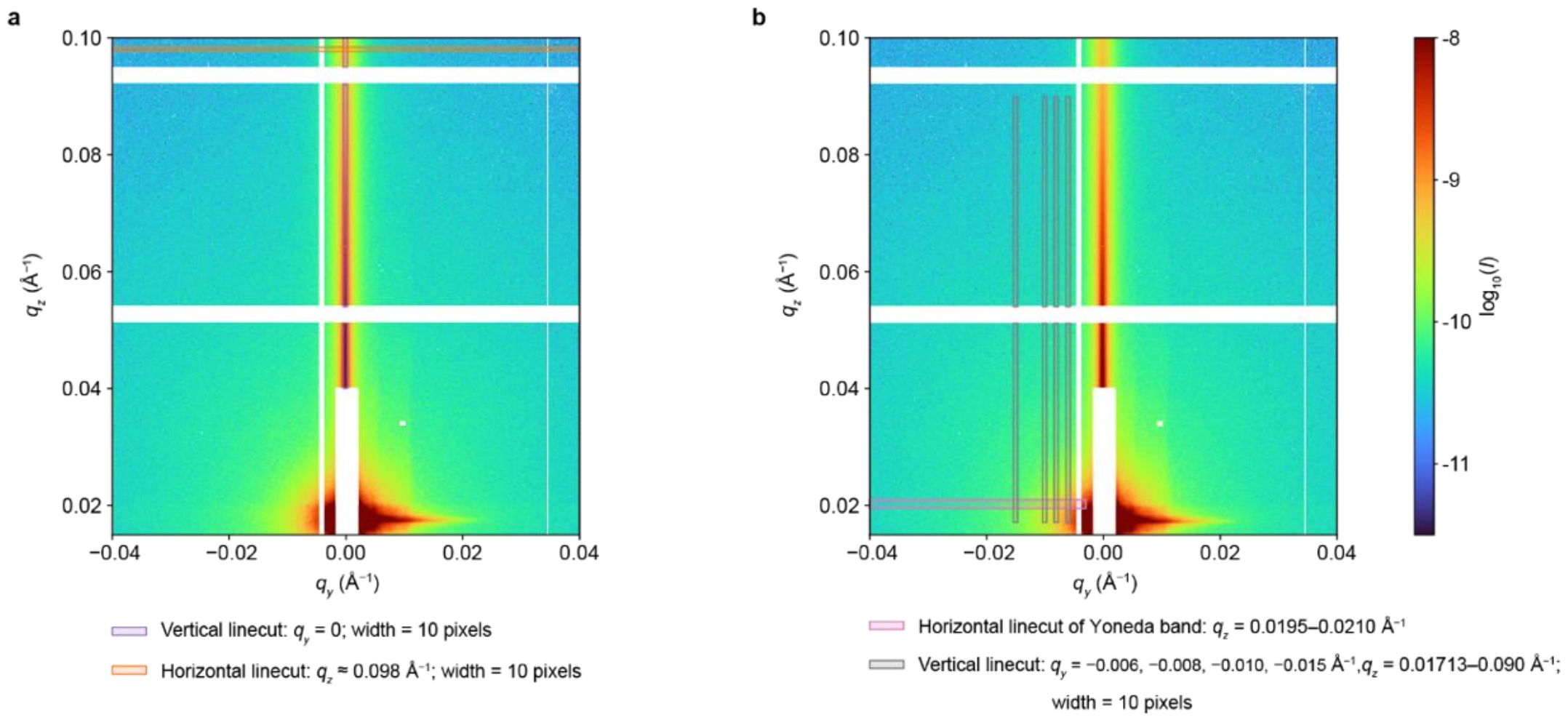

**a.** Linecut positions used to fit the background scattering model of the bare helium–water interface. **b,** Linecut positions used to fit the protein interfacial scattering model. The first 2D GISAXS frame of LG was used for illustration.

A bare helium/water interface was first modeled as a reference to account for scattering arising from the underlying interface. The model consisted of He and water phases with scattering length densities of $1.4 \times 10^{-9}$ and $9.46 \times 10^{-6}$ $Å^{-2}$, respectively. Interfacial roughness was described using a self-affine fractal correlation model combined with a hyperbolic-tangent interfacial transition profile. The fitted parameters were the root-mean-square roughness, $\sigma$, the lateral correlation length, $\xi$, and the Hurst exponent, $H$, together with a global intensity scale factor and a constant background. The reference model was fitted to the first GISAXS frame acquired at the onset of interfacial compression using two linecuts simultaneously: a 10-pixel-wide vertical cut centered at $q_y = 0$, extending over the available unblocked $q_z$ range up to 0.10 $Å^{-1}$, and a 10-pixel-wide horizontal cut centered at $q_z \approx 0.098$ $Å^{-1}$ over $|q_y| \leq 0.04$ $Å^{-1}$ (Supplementary Fig. 4a). For the horizontal cut, intensities on the positive- and negative-$q_y$ sides were symmetrized using their geometric mean. This model successfully reproduced most of the scattering intensity near $q_y = 0$ for all samples (Supplementary Fig. 5 shows a representative example). The remaining scattering intensity was primarily concentrated around the Yoneda band and specular reflection, potentially arising from protein structures at the air–water interface and instrumental parasitic scattering.

**Supplementary Fig. 5: Bare Helium/water interface model fitting of the initial GISAXS pattern of LG.**

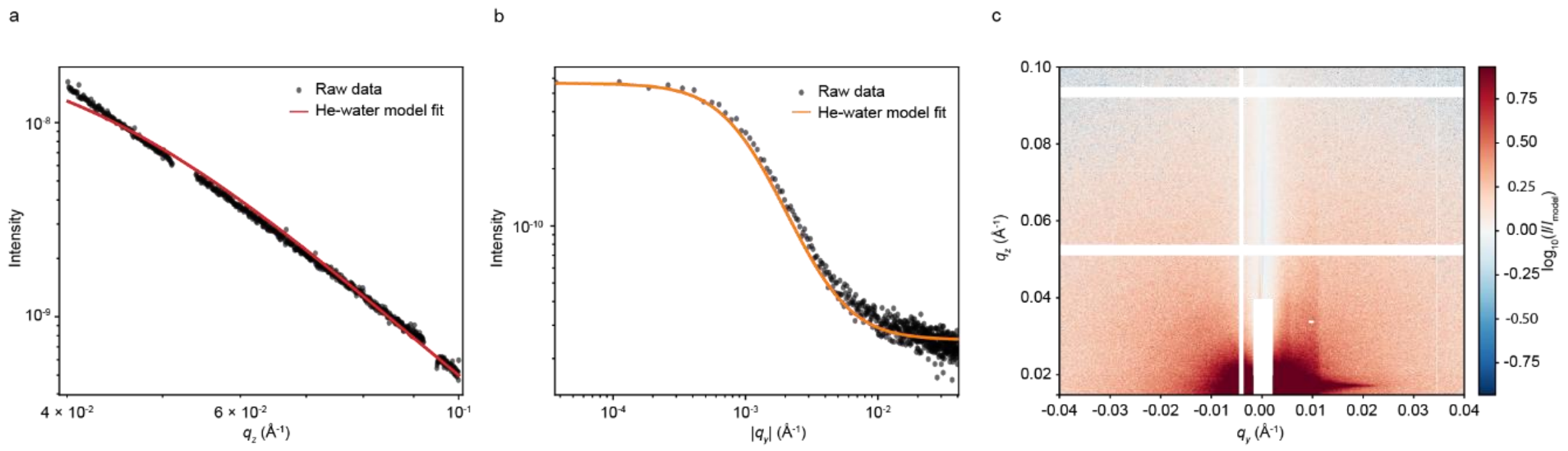

**a.** Fitting results for the vertical linecut centered at $q_y = 0$. **b,** Fitting results for the horizontal linecut centered at $q_z \approx 0.098$ $Å^{-1}$. **c,** 2D intensity-ratio map showing the experimental-to-simulated scattering intensity ratio ($I_{exp}/I_{model}$) on a logarithmic scale.

The fitted helium–water scattering contribution from the first GISAXS frame was subtracted from all subsequent frames to isolate the residual scattering signal, which was assumed to originate predominantly from the protein-stabilized interface. This contribution was modeled by simultaneously fitting the horizontal Yoneda-band cut and four vertical cuts using a single set of shared model parameters (Supplementary Fig. 4b).

To characterize the lateral scattering within the Yoneda band, we employed a continuous broken-power-law model:

$$\Delta I(q) = \begin{cases} I_{\text{break}} \left( \dfrac{q}{q_{\text{break}}} \right)^{-m_1}, q \leq q_{\text{break}} \\ I_{\text{break}} \left( \dfrac{q}{q_{\text{break}}} \right)^{-m_2}, q > q_{\text{break}} \end{cases} \tag{3}$$

where $q = |q_y|$, $q_{\text{break}}$ is the crossover wavevector, $I_{\text{break}}$ is the scattering intensity at the crossover, and $m_1$ and $m_2$ are the positive power-law exponents describing the low- and high-$|q_y|$ regimes, respectively. The fitting range was restricted to $0.003 < |q_y| < 0.050$ $Å^{-1}$. The crossover wavevector was converted to a characteristic lateral length scale according to

$$L_{\text{break}} = \frac{2\pi}{q_{\text{break}}} \tag{4}$$

and expressed in nanometers.

Scattering intensity was consistently higher on the positive than on the negative $q_y$ side near both the Yoneda band and the specular reflection across all samples. As this asymmetry was common to all samples, it was attributed to the experimental geometry. Accordingly, only the negative-$q_y$ side of the Yoneda-band profile was used for quantitative fitting to avoid potential geometric bias.

To account for the out-of-plane scattering dependence, the lateral model was extended to two dimensions by introducing an effective scattering coordinate:

$$q_{\text{eff}} = \sqrt{{q_y}^2 + \Lambda^2 \left( q_z - q_{z,\text{Y}} \right)^2} \tag{5}$$

where $q_{z,Y}$ is the center of the Yoneda band. $\Lambda$ is an anisotropy parameter controlling the relative scaling of the lateral and out-of-plane scattering directions. It describes the relative decay of scattering intensity along the two directions and corresponds to the ratio of the horizontal to vertical semi-axes of the iso-intensity contours of the model. The broken-power-law function was then evaluated as a function of $q_{\mathrm{eff}}$. At $q_z = q_{z,Y}$, $q_{eff}$ reduces to $|q_y|$, ensuring consistency between the two-dimensional model and the horizontal Yoneda-band profile. The four vertical cuts were fitted over the $q_z$ range from the specular reflection to 0.090 $Å^{-1}$.

The shared model parameters were optimized by nonlinear least-squares fitting in logarithmic intensity space, minimizing the sum of squared differences between the base-10 logarithms of the experimental and simulated intensities. To prevent longer line cuts from receiving disproportionate weight, residuals from each line cut were normalized by the square root of the corresponding number of data points.

The goodness of fit was quantified using the root mean square error in logarithmic intensity space (RMSE), calculated as

$$\mathrm{RMSE} = \sqrt{\frac{1}{N}\sum_{i=1}^{N}\left[\log_{10}\left(I_{\mathrm{exp,i}}\right) - \log_{10}\left(I_{\mathrm{model,i}}\right)\right]^2} \tag{6}$$

where $I_{\mathrm{exp,i}}$ and $I_{\mathrm{model,i}}$ represent the experimental and simulated scattering intensities, respectively, and $N$ is the number of valid data points. The logarithmic formulation was used to account for the broad dynamic range of GISAXS intensities and to reduce the dominance of high-intensity regions during fitting.

Parameter uncertainties were estimated using the HC3 heteroscedasticity-robust covariance estimator based on the residuals and Jacobian matrix of the weighted nonlinear least-squares fit. Error bars represent ±1 standard error, with uncertainty limits back-transformed from logarithmic space where applicable.

Fit quality was evaluated separately for horizontal and vertical linecuts. In addition, a two-dimensional RMSE was calculated by comparing experimental and simulated intensities within the selected reciprocal-space region, excluding beam-blocked pixels, non-finite values and non-positive intensities. The two-dimensional RMSE was used as an independent measure of model agreement and was not directly minimized during parameter optimization.

Representative results of the second-step fitting and 2D residual maps obtained after the complete two-step fitting procedure for all six pulse proteins at surface pressures of approximately 20 mN/m are shown in Supplementary Figs. 6–11. For all the samples, three regions showed systematic deviations between the experimental and simulated scattering intensities: (i) a narrow vertical region at $|q_y| < 0.002$ $Å^{-1}$, where the model underestimated the intensity due to the presence of additional intensity related to the direct beam divergence, with the resolution limit q = 0.003 $Å^{-1}$; (ii) a fan-shaped region spanning $0.002 < |q_y| < 0.006$ $Å^{-1}$ and extending from the Yoneda band to approximately $q_z = 0.026$ $Å^{-1}$, where the model overestimated the intensity; and (iii) the region below the Yoneda band, where the model underestimated the intensity. The underestimation in region (i) may partly result from increased interfacial roughness during compression, which could broaden the vertical scattering streak around $q_y = 0$. In addition, the model was insufficiently constrained at low $|q_y|$ because the beam stop obscured the Yoneda-band signal within $|q_y| < 0.002$ $Å^{-1}$. This lack of experimental information may also contribute to the overestimation in region (ii). The residual scattering in region (iii) extended on both sides of the specular axis, with a pronounced intensity asymmetry between positive and negative $q_y$. As the asymmetry was consistently observed across all samples and was present from the first frame of compression, it was considered likely to arise from experimental misalignment[23,24]. Scattering below the Yoneda band includes contributions from both surface structures and parasitic background scattering, including scattering from beamline components and the beamstop[19]. Because these contributions could not be reliably distinguished, no additional scattering component was introduced to account for the residual signals in this region.

Compared with the other pulse proteins, BBG exhibited substantially weaker diffuse scattering over most of the measured reciprocal-space region (Supplementary Fig. 4b). In Supplementary Fig. 6, the scattering intensity of BBG appeared at identical discrete values across multiple regions, consistent with the signal approaching the lower detection limit of the detector. The origin of this unusually weak scattering remains unclear. One possible explanation is a lower amount of protein adsorbed at the air–water interface, which could reduce the scattering intensity under otherwise comparable conditions[25]. Consequently, the measured intensity over much of the reciprocal-space region may not reliably reflect the underlying interfacial structure of BBG, limiting the reliability of its quantitative GISAXS analysis. This was reflected in the joint broken-power-law fitting, which showed poorer agreement between the experimental and simulated scattering profiles for BBG and yielded fitting results that differed markedly from those of the other proteins (Fig.3 and Supplementary Fig. 6).

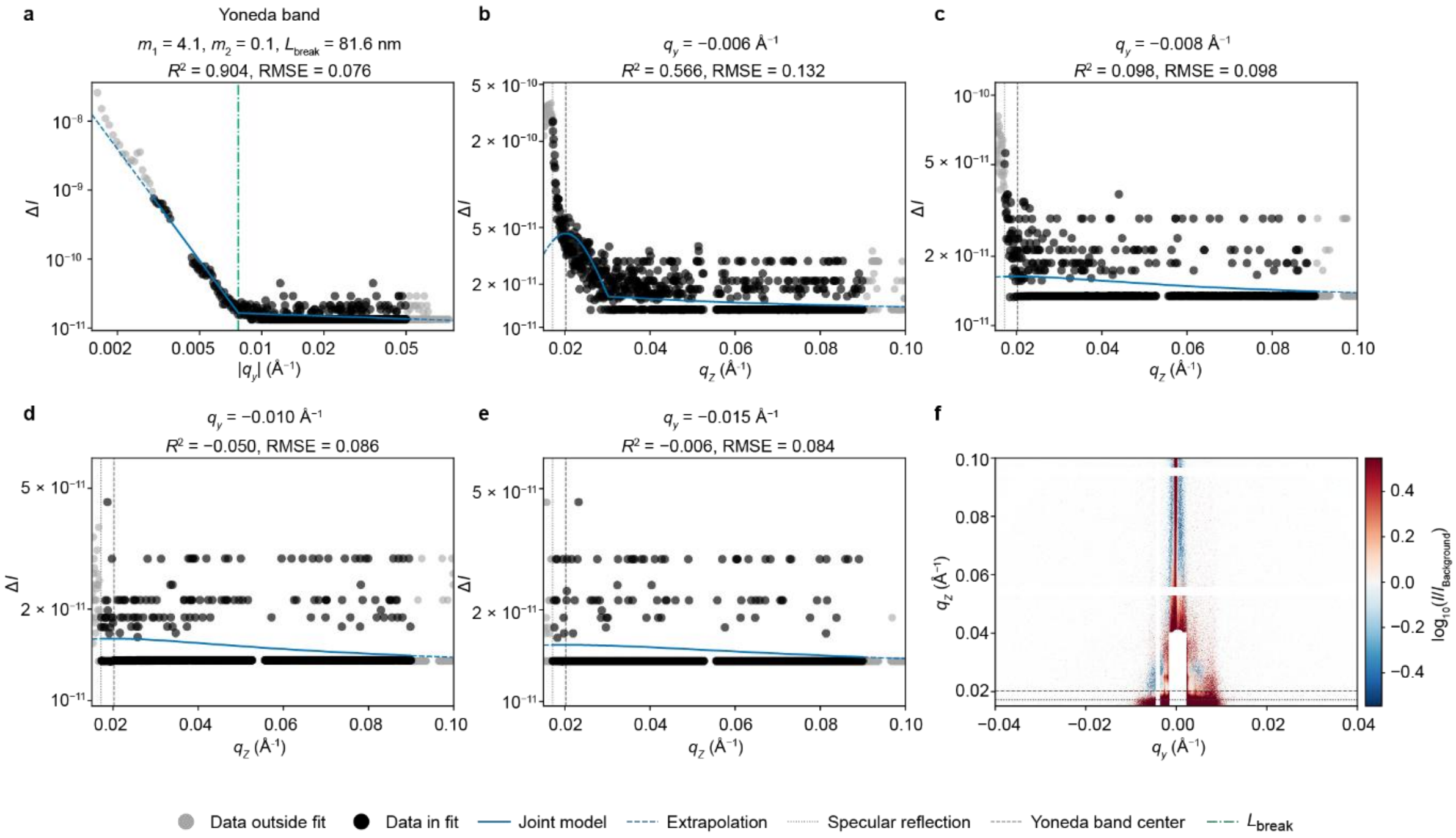

**Supplementary Fig. 6: Joint broken-power-law fitting of GISAXS scattering from BBG at ~20 mN/m.**

**a.** Fitting results for the horizontal linecut through the Yoneda band over $0.003 < |q_y| < 0.050$ $Å^{-1}$. The green vertical line indicates the fitted crossover wavevector, $q_{break}$. **b–e,** Fitting results for the vertical linecuts centered at $q_y = -0.006$, $-0.008$, $-0.010$, and $-0.015$ $Å^{-1}$, respectively. $\Delta I$ represents the residual scattering intensity obtained by subtracting the fitted bare He–water interface contribution from the experimental intensity. Black points represent experimental data included in the fitting (from the specular position to $q_z = 0.090$ $Å^{-1}$), whereas gray points indicate data outside the fitted $q_z$ range. Dotted and dashed vertical lines indicate the specular position and the center of the Yoneda band, respectively. **f,** 2D intensity-ratio map showing the experimental-to-simulated scattering intensity ratio ($I_{exp}/I_{model}$) on a logarithmic scale, where $I_{model}$ is the sum of the bare He–water interface and joint broken-power-law model contributions.

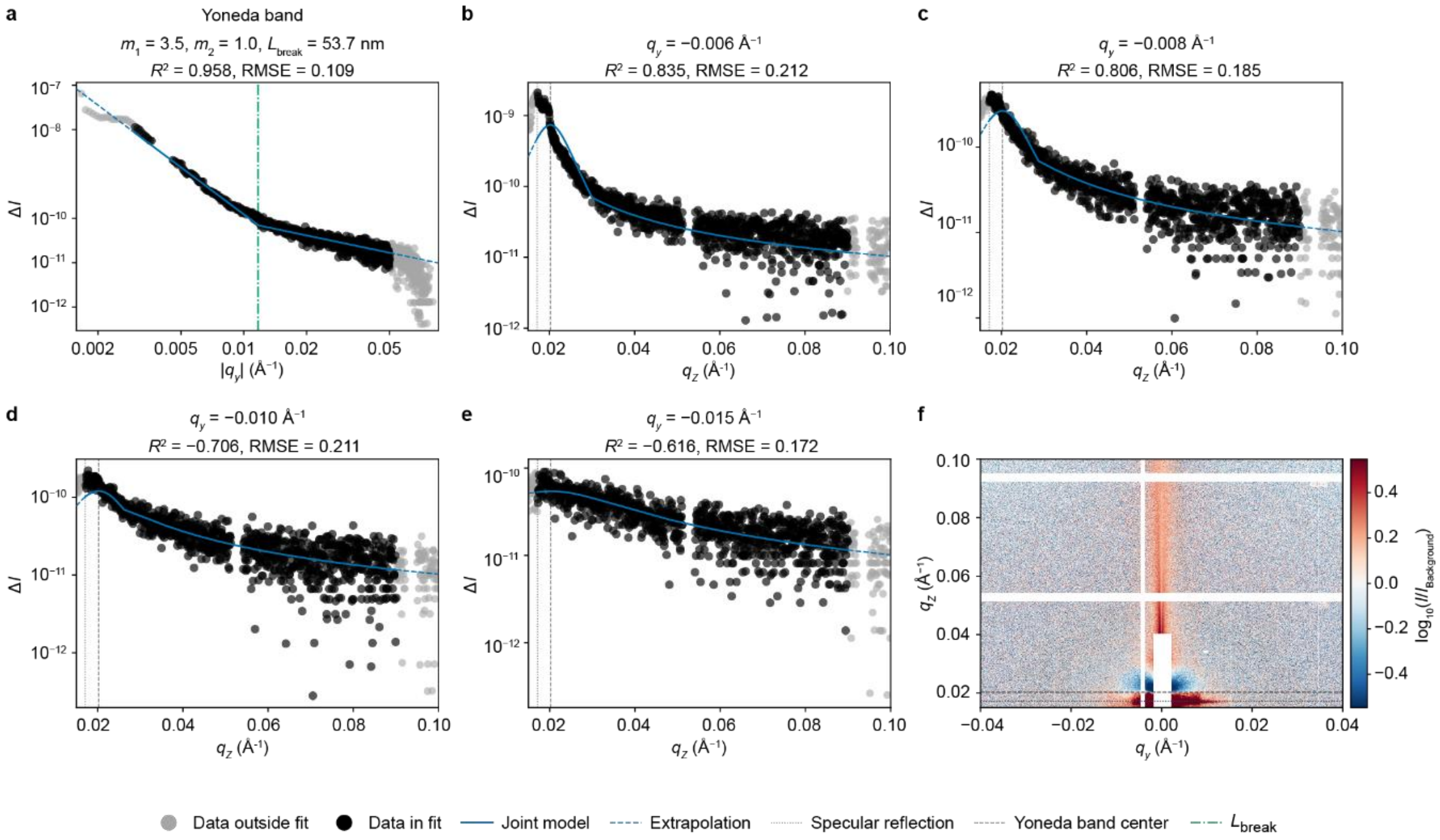

**Supplementary Fig. 7: Joint broken-power-law fitting of GISAXS scattering from KBG at ~20 mN/m. a,** Fitting results for the horizontal linecut through the Yoneda band over $0.003 < |q_y| < 0.050$ $Å^{-1}$. The green vertical line indicates the fitted crossover wavevector, $q_{break}$. **b–e,** Fitting results for the vertical linecuts centered at $q_y$ = −0.006, −0.008, −0.010, and −0.015 $Å^{-1}$, respectively. $\Delta I$ represents the residual scattering intensity obtained by subtracting the fitted bare He–water interface contribution from the experimental intensity. Black points represent experimental data included in the fitting (from the specular position to $q_z$ = 0.090 $Å^{-1}$), whereas gray points indicate data outside the fitted $q_z$ range. Dotted and dashed vertical lines indicate the specular position and the center of the Yoneda band, respectively. **f,** 2D intensity-ratio map showing the experimental-to-simulated scattering intensity ratio ($I_{exp}/I_{model}$) on a logarithmic scale, where $I_{model}$ is the sum of the bare He–water interface and joint broken-power-law model contributions.

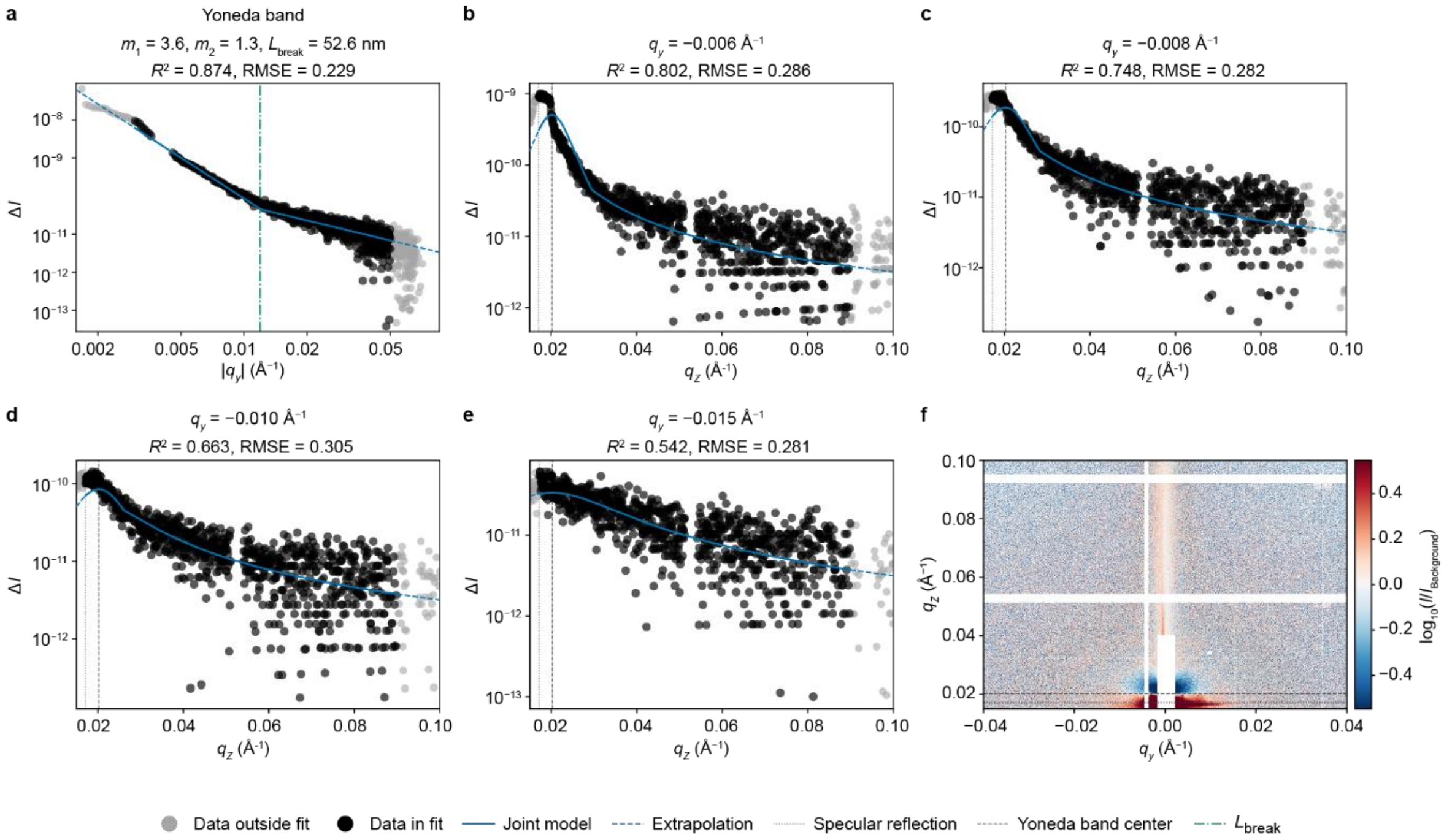

**Supplementary Fig. 8: Joint broken-power-law fitting of GISAXS scattering from PBG at ~20 mN/m. a,** Fitting results for the horizontal linecut through the Yoneda band over $0.003 < |q_y| < 0.05$ $Å^{-1}$. The green vertical line indicates the fitted crossover wavevector, $q_{break}$. **b–e,** Fitting results for the vertical linecuts centered at $q_y$ = −0.006, −0.008, −0.010, and −0.015 $Å^{-1}$, respectively. $\Delta I$ represents the residual scattering intensity obtained by subtracting the fitted bare He–water interface contribution from the experimental intensity. Black points represent experimental data included in the fitting (from the specular position to $q_z$ = 0.090 $Å^{-1}$), whereas gray points indicate data outside the fitted $q_z$ range. Dotted and dashed vertical lines indicate the specular position and the center of the Yoneda band, respectively. **f,** 2D intensity-ratio map showing the experimental-to-simulated scattering intensity ratio ($I_{exp}/I_{model}$) on a logarithmic scale, where $I_{model}$ is the sum of the bare He–water interface and joint broken-power-law model contributions.

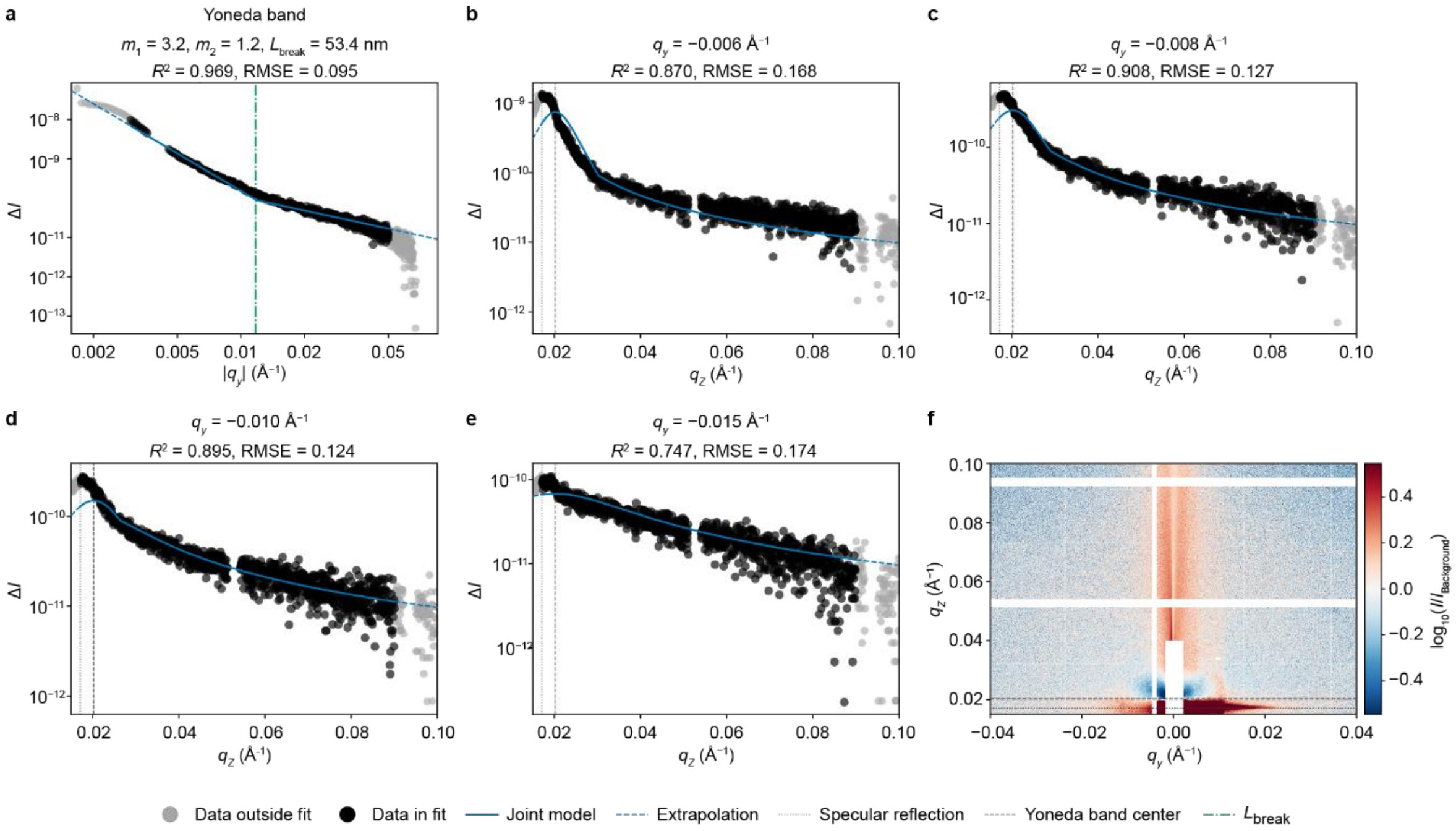

**Supplementary Fig. 9: Joint broken-power-law fitting of GISAXS scattering from LG at ~20 mN/m. a,** Fitting results for the horizontal linecut through the Yoneda band over $0.003 < |q_y| < 0.050$ $Å^{-1}$. The green vertical line indicates the fitted crossover wavevector, $q_{break}$. **b–e,** Fitting results for the vertical linecuts centered at $q_y$ = −0.006, −0.008, −0.010, and −0.015 $Å^{-1}$, respectively. $\Delta I$ represents the residual scattering intensity obtained by subtracting the fitted bare He–water interface contribution from the experimental intensity. Black points represent experimental data included in the fitting (from the specular position to $q_z$ = 0.090 $Å^{-1}$), whereas gray points indicate data outside the fitted $q_z$ range. Dotted and dashed vertical lines indicate the specular position and the center of the Yoneda band, respectively. **f,** 2D intensity-ratio map showing the experimental-to-simulated scattering intensity ratio ($I_{exp}/I_{model}$) on a logarithmic scale, where $I_{model}$ is the sum of the bare He–water interface and joint broken-power-law model contributions.

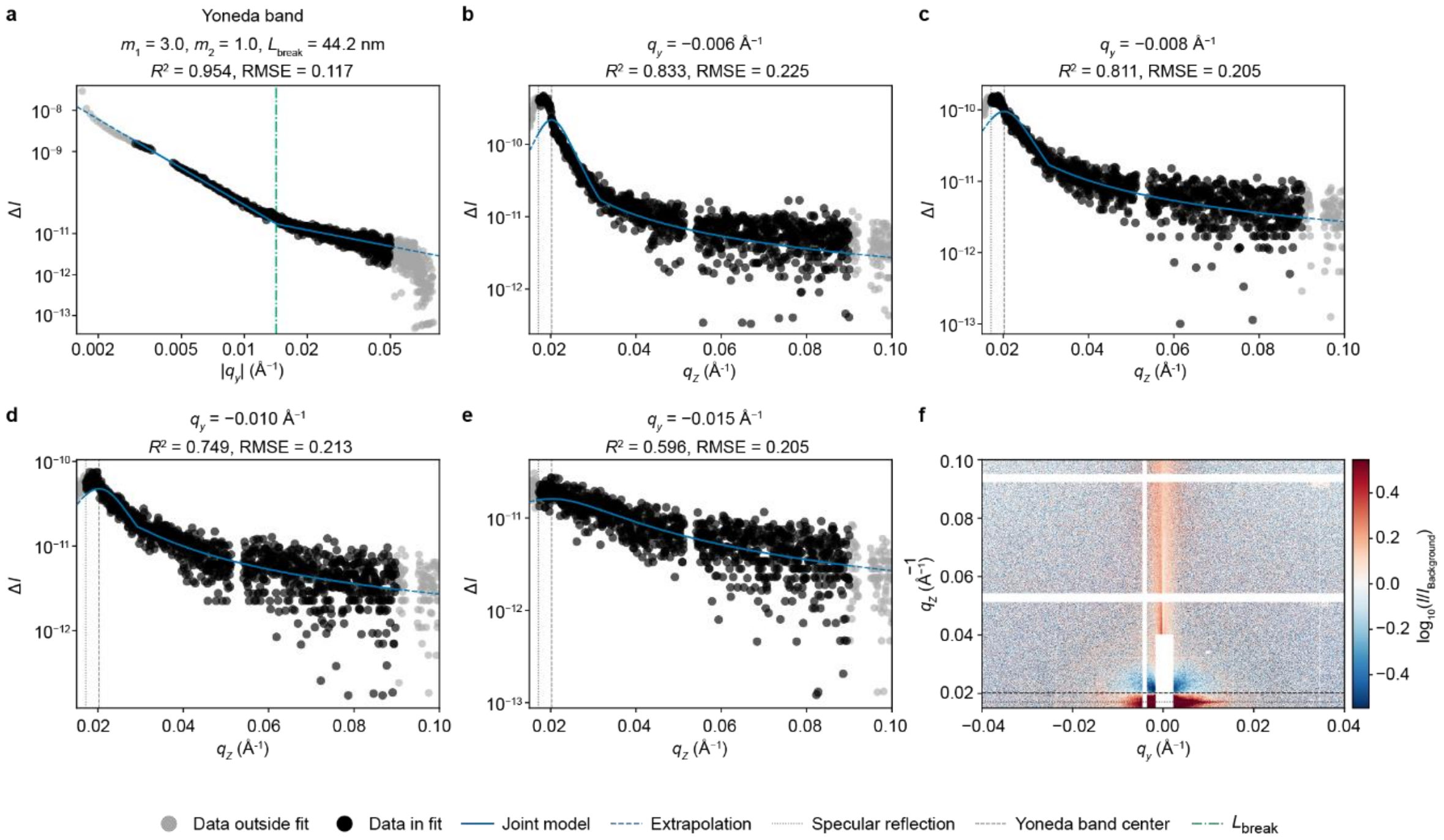

**Supplementary Fig. 10: Joint broken-power-law fitting of GISAXS scattering from MBG at ~20 mN/m. a,** Fitting results for the horizontal linecut through the Yoneda band over $0.003 < |q_y| < 0.050$ $Å^{-1}$. The green vertical line indicates the fitted crossover wavevector, $q_{break}$. **b–e,** Fitting results for the vertical linecuts centered at $q_y$ = −0.006, −0.008, −0.010, and −0.015 $Å^{-1}$, respectively. $\Delta I$ represents the residual scattering intensity obtained by subtracting the fitted bare He–water interface contribution from the experimental intensity. Black points represent experimental data included in the fitting (from the specular position to $q_z$ = 0.090 $Å^{-1}$), whereas gray points indicate data outside the fitted $q_z$ range. Dotted and dashed vertical lines indicate the specular position and the center of the Yoneda band, respectively. **f,** 2D intensity-ratio map showing the experimental-to-simulated scattering intensity ratio ($I_{exp}/I_{model}$) on a logarithmic scale, where $I_{model}$ is the sum of the bare He–water interface and joint broken-power-law model contributions.

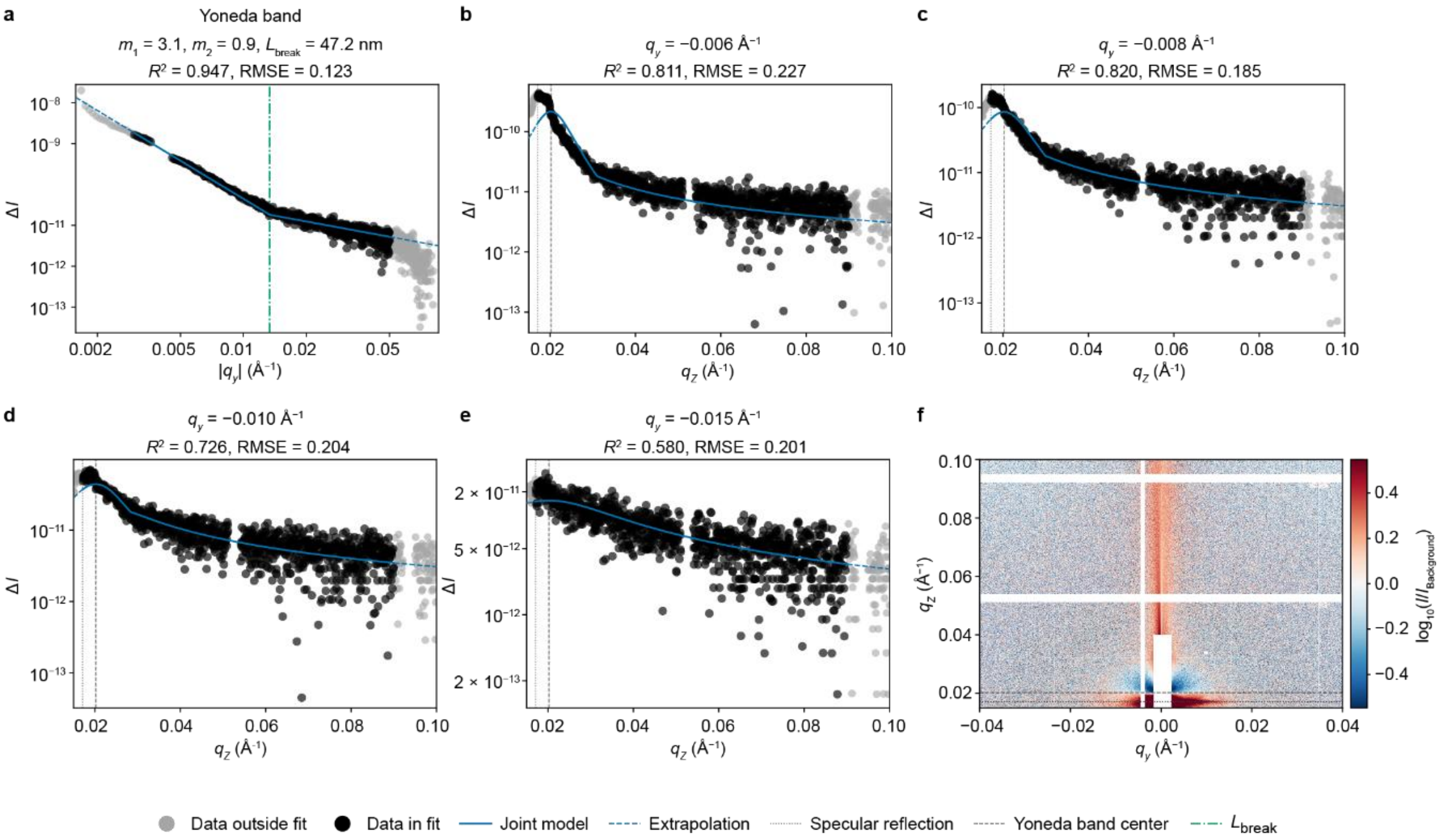

**Supplementary Fig. 11: Joint broken-power-law fitting of GISAXS scattering from PPG at ~20 mN/m. a,** Fitting results for the horizontal linecut through the Yoneda band over $0.003 < |q_y| < 0.050$ $Å^{-1}$. The green vertical line indicates the fitted crossover wavevector, $q_{break}$. **b–e,** Fitting results for the vertical linecuts centered at $q_y$ = −0.006, −0.008, −0.010, and −0.015 $Å^{-1}$, respectively. $\Delta I$ represents the residual scattering intensity obtained by subtracting the fitted bare He–water interface contribution from the experimental intensity. Black points represent experimental data included in the fitting (from the specular position to $q_z$ = 0.090 $Å^{-1}$), whereas gray points indicate data outside the fitted $q_z$ range. Dotted and dashed vertical lines indicate the specular position and the center of the Yoneda band, respectively. **f,** 2D intensity-ratio map showing the experimental-to-simulated scattering intensity ratio ($I_{exp}/I_{model}$) on a logarithmic scale, where $I_{model}$ is the sum of the bare He–water interface and joint broken-power-law model contribution

# Supplementary Note 4: Fitting workflow and parameter constraints for dual-mode relaxation modeling

This Supplementary Note provides additional details on the fitting procedure used to characterize the temperature-dependent adsorption dynamics of pulse proteins at the air–water interface. The workflow illustrates data preprocessing, identification of the critical time, time-dependent weighting, joint optimization of α- and β-relaxation parameters across temperatures, and evaluation of fitting quality. The model parameter ranges and constraints, together with the optimization and weighting settings, are also provided to ensure the transparency and reproducibility of the fitting procedure.

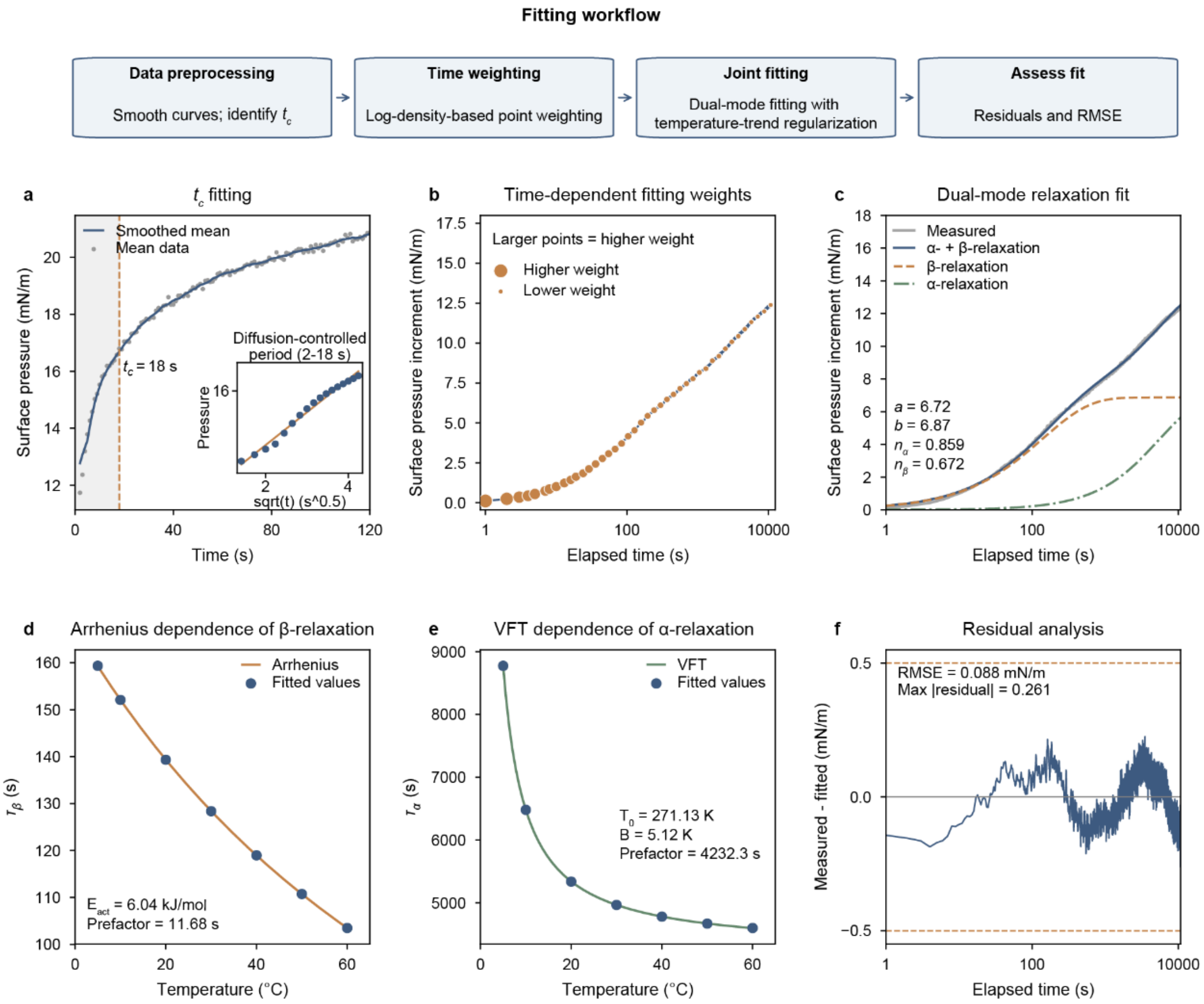

**Supplementary Fig. 12: Workflow for modeling temperature-dependent adsorption dynamics using a dual-mode relaxation model.** The fitting procedure is illustrated using KBG at 20 °C as a representative

example. **a,** Identification of the critical time, $t_c$, separating the initial diffusion-controlled regime from the subsequent relaxation regime. The inset shows the initial linear relationship between surface pressure and the square root of adsorption time. **b,** Time-dependent weighting of individual data points based on their local spacing along the logarithmic elapsed-time axis, with larger symbols indicating higher fitting weights. **c,** Representative fit of the surface pressure increment and its decomposition into α- and β-relaxation contributions. **d,e,** Temperature dependence of the characteristic relaxation times of β-relaxation (d) and α-relaxation (e), described by the Arrhenius and Vogel–Fulcher–Tammann (VFT) equations, respectively. Symbols represent relaxation times obtained from the joint fitting of adsorption curves across seven temperatures, and solid lines represent the corresponding temperature-dependent fits. The Arrhenius and VFT relationships were also incorporated into the joint optimization as temperature-trend regularization terms. **f,** Residuals of the representative fit. Horizontal dashed lines indicate reference deviations of ± 0.5 mN/m. RMSE, root mean square error.

**Table 2: Model parameters and constraints for dual-mode relaxation modeling.**

| Parameter | Description | Unit | Range or constraint |
| --- | --- | --- | --- |
| $a$ | α-relaxation amplitude | $\mathrm{mN\ m^{-1}}$ | $\geq 0$ |
| $b$ | β-relaxation amplitude | $\mathrm{mN\ m^{-1}}$ | $\geq 0$ |
| $\tau_\beta$ | Characteristic time of β-relaxation | s | $> 10$ |
| $\tau_\alpha$ | Characteristic time of α-relaxation | s | $\tau_\beta < \tau_\alpha < 10,800$ |
| $n_\beta$ | β-relaxation exponent | Dimensionless | $0 < n_\beta < 2$ |
| $n_\alpha$ | α-relaxation exponent | Dimensionless | $0 < n_\alpha < 2$ |
| $\tau_{\beta,0}$ | Arrhenius pre-exponential factor | s | $> 0$ |
| $E_{\mathrm{act}}$ | Apparent activation energy of β-relaxation | $\mathrm{kJ\ mol^{-1}}$ | $\geq 0$ |
| $\tau_{\alpha,0}$ | VFT pre-exponential factor | s | $> 0$ |
| $B$ | VFT temperature-sensitivity parameter | K | $> 0$ |
| $T_0$ | Vogel temperature | °C | −10 to 5 |
| $\tau_\beta(T)$ | Temperature dependence of β-relaxation time | — | Monotonically decreasing |
| $\tau_\alpha(T)$ | Temperature dependence of α-relaxation time | — | Monotonically decreasing |

**Table note:** The ordering and upper limit of the relaxation times were imposed through penalty terms. The relaxation times were constrained to decrease monotonically with increasing temperature, consistent with the expected temperature dependence of thermally activated relaxation processes. The VFT exponent, $B/(T - T_0)$, was restricted to positive values not exceeding 50 in the final temperature-dependent fit.

## References

1 Shevkani, K., Singh, N., Chen, Y., Kaur, A. & Yu, L. Pulse proteins: secondary structure, functionality and applications. *J Food Sci Technol* **56**, 2787–2798 (2019). https://doi.org/10.1007/s13197-019-03723-8

2 Zhu, X. *et al.* Pulse Protein Isolates as Competitive Food Ingredients: Origin, Composition, Functionalities, and the State-of-the-Art Manufacturing. *Foods* **13**, 6 (2024).

3 Shen, P., Ha, S. M. L., Peng, J., Landman, J. & Sagis, L. M. C. Role of pulse globulins and albumins in air-water interface and foam stabilization. *Food Hydrocolloids* **160**, 110792 (2025). https://doi.org/10.1016/j.foodhyd.2024.110792

4 Boonkor, P., Landman, J., Gamonpilas, C. & Sagis, L. M. C. Interfacial and foam-stabilizing properties of Mung bean and Pigeon pea proteins obtained from wet conventional extraction. *Food Hydrocolloids* **178**, 112681 (2026). https://doi.org/10.1016/j.foodhyd.2026.112681

5 Shen, P. *et al.* Role of globulins and albumins in oil-water interface and emulsion stabilization properties of pulse proteins. *Food Hydrocolloids* **167**, 111463 (2025). https://doi.org/10.1016/j.foodhyd.2025.111463

6 Derbyshire, E., Wright, D. J. & Boulter, D. Legumin and vicilin, storage proteins of legume seeds. *Phytochemistry* **15**, 3–24 (1976). https://doi.org/https://doi.org/10.1016/S0031-9422(00)89046-9

7 Ma, Y. & Bliss, F. Seed proteins of common bean 1. *Crop Science* **18**, 431–437 (1978).

8 Montoya, C. A., Lallès, J.-P., Beebe, S. & Leterme, P. Phaseolin diversity as a possible strategy to improve the nutritional value of common beans (Phaseolus vulgaris). *Food*

*Research International* **43**, 443–449 (2010). https://doi.org/https://doi.org/10.1016/j.foodres.2009.09.040

9 Khazaei, H. *et al.* Seed Protein of Lentils: Current Status, Progress, and Food Applications. *Foods* **8**, 391 (2019).

10 Shevkani, K., Sharma, P., Singh, B., Kaur, A. & Singh, N. Structural, techno-functional and nutraceutical properties of lentil proteins – a concise review. *International Journal of Food Science and Technology* **59**, 6875–6884 (2024). https://doi.org/10.1111/ijfs.17491

11 Shrestha, S., van't Hag, L., Haritos, V. & Dhital, S. Comparative study on molecular and higher-order structures of legume seed protein isolates: Lentil, mungbean and yellow pea. *Food Chemistry* **411**, 135464 (2023).

12 Chang, L., Gu, Z., Bandillo, N., Chen, B. & Rao, J. Fractionation, structural characteristics, functionality, aromatic profile, and in vitro digestibility of lentil (Lens culinaris) proteins. *ACS Food Science & Technology* **3**, 478–488 (2023).

13 Sáenz de Miera, L. E., Ramos, J. & Pérez de la Vega, M. A comparative study of convicilin storage protein gene sequences in species of the tribe Vicieae. *Genome* **51**, 511–523 (2008). https://doi.org/10.1139/g08-036

14 Tarahi, M. The Potential Application of Mung Bean (Vigna radiata L.) Protein in Plant-Based Food Analogs: A Review. *Legume Science* **6**, e70011 (2024). https://doi.org/10.1002/leg3.70011

15 Mendoza, E. M., Adachi, M., Bernardo, A. E. & Utsumi, S. Mungbean [Vigna radiata (L.) Wilczek] globulins: purification and characterization. *J Agric Food Chem* **49**, 1552–1558 (2001). https://doi.org/10.1021/jf001041h

16 Haji, A. *et al.* Nutritional Composition, Bioactive Compounds, Food Applications, and Health Benefits of Pigeon Pea (Cajanus cajan L. Millsp.): A Review. *Legume Science* **6**, e233 (2024). https://doi.org/10.1002/leg3.233

17 Locali-Pereira, A. R. *et al.* Large-Scale Chromatography for the Isolation of 7S Globulin Enriched Fraction from Pigeon Pea Seeds. *Journal of Agricultural and Food Chemistry* **73**, 11288–11302 (2025). https://doi.org/10.1021/acs.jafc.5c01681

18 Tanaka, M., Krafft, M. P. & Pasc, A. Higher-order mesoscopic self-assembly of fluorinated surfactants on water surfaces. *NPG Asia Materials* **15**, 23 (2023). https://doi.org/10.1038/s41427-023-00466-z

19 Jung, F. A. & Papadakis, C. M. Strategy to simulate and fit 2D grazing-incidence small-angle X-ray scattering patterns of nanostructured thin films. *J Appl Crystallogr* **56**, 1330–1347 (2023). https://doi.org/10.1107/s1600576723006520

20 Yoneda, Y. Anomalous Surface Reflection of X Rays. *Physical Review* **131**, 2010–2013 (1963). https://doi.org/10.1103/PhysRev.131.2010

21 Li, N. *et al.* Abnormal strong burn-in degradation of highly efficient polymer solar cells caused by spinodal donor-acceptor demixing. *Nature Communications* **8**, 14541 (2017). https://doi.org/10.1038/ncomms14541

22 Schlipf, J. & Müller-Buschbaum, P. Structure of Organometal Halide Perovskite Films as Determined with Grazing-Incidence X-Ray Scattering Methods. *Advanced Energy Materials* **7**, 1700131 (2017). https://doi.org/10.1002/aenm.201700131

23 Perkinson, J. C. *et al.* Sawtooth structure formation under nonlinear-regime ion bombardment. *Journal of Physics: Condensed Matter* **30**, 294004 (2018). https://doi.org/10.1088/1361-648X/aac460

24 Jergel, M. *et al.* Extreme X-ray beam compression for a high-resolution table-top grazing-incidence small-angle X-ray scattering setup. *Journal of Applied*

*Crystallography* **46**, 1544–1550 (2013). https://doi.org/doi:10.1107/S0021889813024138

25 Kikhney, A. G. & Svergun, D. I. A practical guide to small angle X-ray scattering (SAXS) of flexible and intrinsically disordered proteins. *FEBS Letters* **589**, 2570–2577 (2015). https://doi.org/10.1016/j.febslet.2015.08.027

# Extended Data

**Extended Data Fig. 1: Quantitative AFM analysis of pulse protein interfacial structures.**

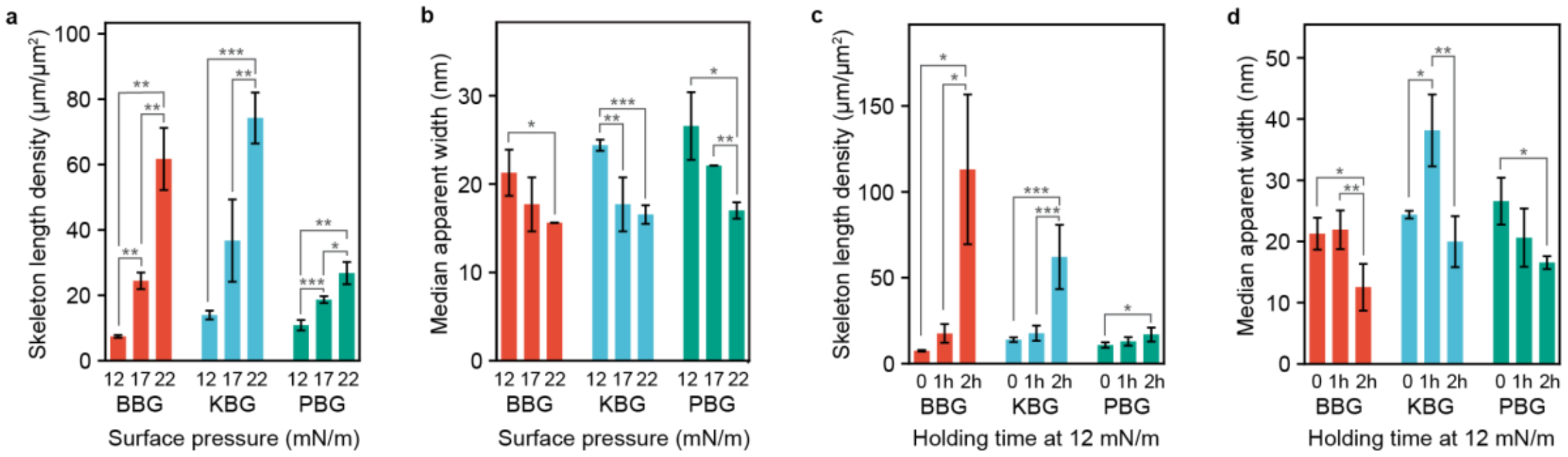

**a,** Skeleton length density and **b,** median apparent structural width of BBG, KBG and PBG at different surface pressures. **c,d,** Corresponding parameters during interfacial aging at 12 mN/m. Data were obtained from $2 \times 2\ \mu m^2$ AFM images and are presented as mean ± s.d. ($n \geq 3$ images per condition). Only significant differences are shown (* $P < 0.05$, ** $P < 0.01$, *** $P < 0.001$).

# Extended Data Fig. 2: Zoomed-in AFM images of pulse proteins at air–water interfaces.

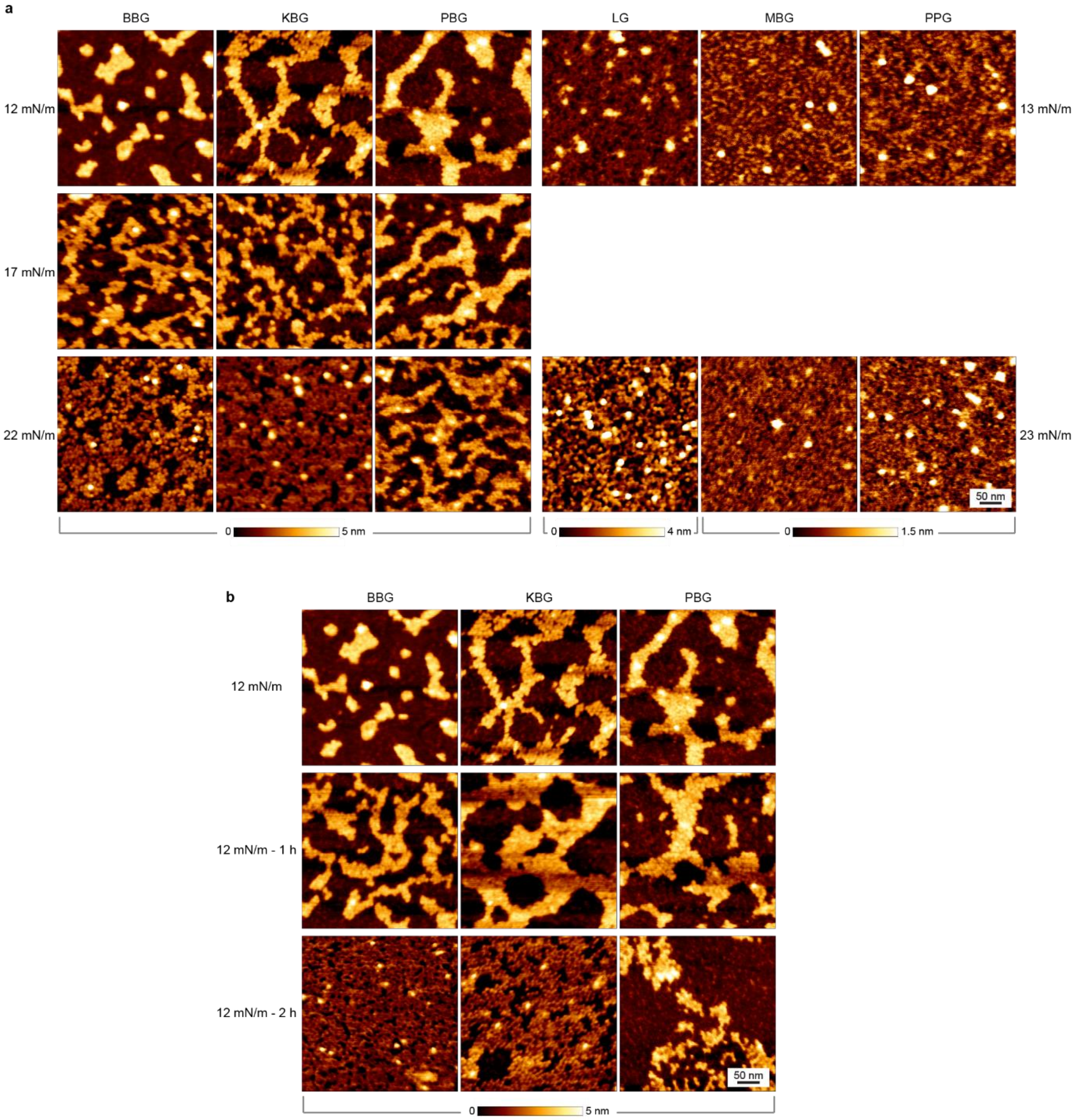

**a,** AFM images of Langmuir–Blodgett films transferred from pulse proteins-stabilized air–water interfaces at surface pressures of 12, 17, and 22 mN/m for BBG, KBG, and PBG, or 13 and 23 mN/m for LG, MBG, and PPG. **b,** AFM images of Langmuir–Blodgett films transferred from common bean proteins-stabilized air–water interfaces (BBG, KBG, and PBG) immediately after reaching a surface pressure of 12 mN/m and after holding the surface pressure at 12 mN/m for 1 and 2 h. All images were acquired over $0.35 \times 0.35\ \mu m^2$ areas with a resolution of $512 \times 512$ pixels. Images for LG were previously reported in Ref 1.

# Extended Data Fig. 3: Feret-diameter distributions of pulse protein interfacial structures at different surface pressures and during ageing.

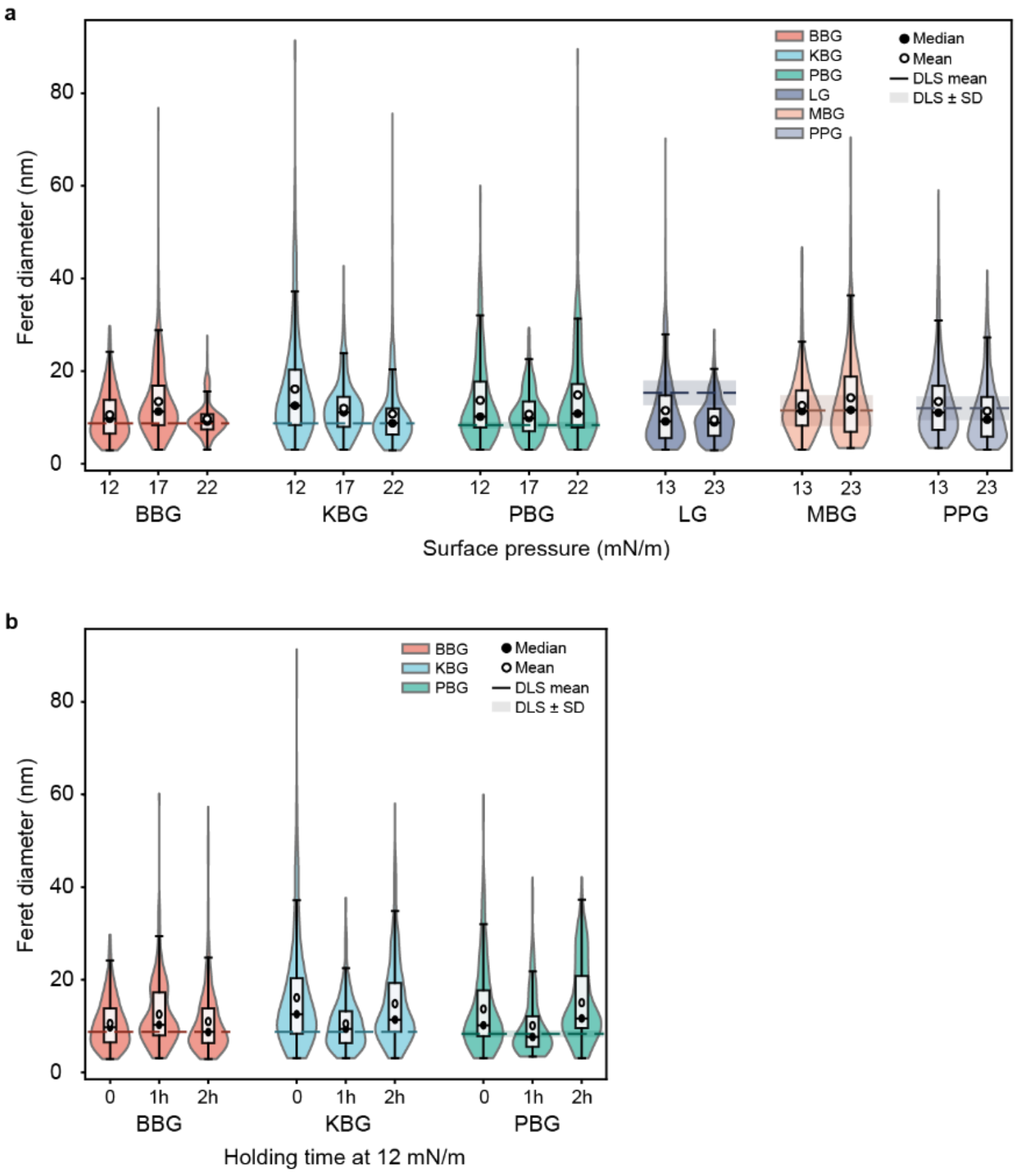

**a,** Distributions of apparent lateral particle size for BBG, KBG and PBG at 12, 17 and 22 mN/m, and for LG, MBG and PPG at 13 and 23 mN/m. **b,** Distributions of apparent lateral particle size for BBG, KBG and PBG immediately after reaching 12 mN/m and after ageing for 1 and 2 h at the same surface pressure. Particle size was quantified as the Feret diameter of segmented protein features in AFM images from Extended Data Fig. 2. Objects with a projected area smaller than 4 $nm^2$ were excluded from the analysis. Violin plots show the particle-size distributions, and embedded box plots indicate the interquartile range; black and open circles denote the median and mean, respectively. Dashed lines indicate the mean particle size measured by dynamic light scattering (DLS) in solution, with shaded regions representing ± s.d. DLS data for LG were previously reported in Ref 1; data for MBG and PPG were previously reported in Ref 2.

**Extended Data Fig. 4: Temperature-dependent adsorption kinetics of plant proteins.**

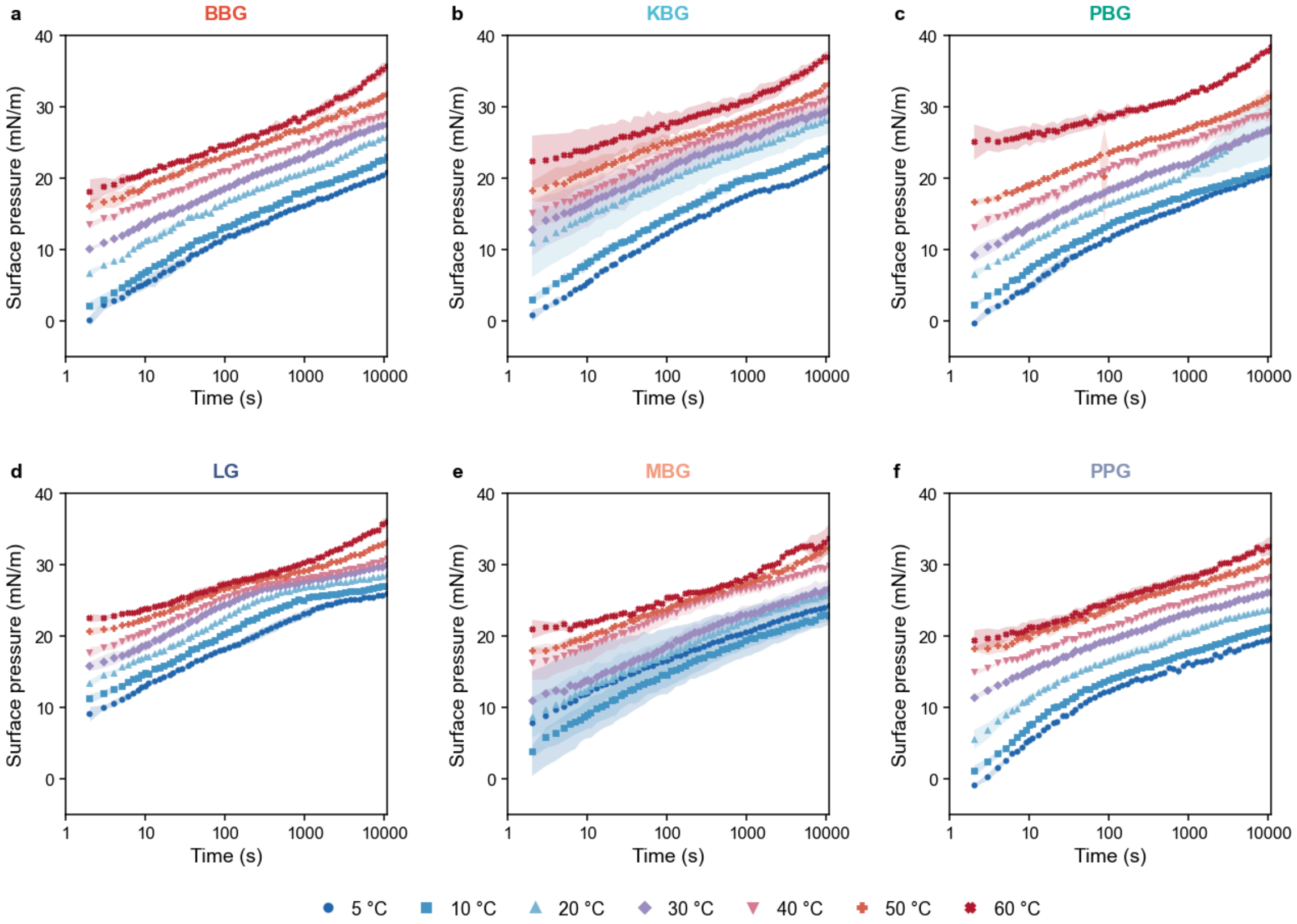

Surface pressure as a function of time for **a,** BBG, **b,** KBG, **c,** PBG, **d,** LG, **e,** MBG and **f,** PPG, respectively, at 5–60 °C. Symbols represent arithmetic means, and shaded bands indicate ±1 standard deviation (SD) across replicate measurements at each time point. SD was calculated using the sample standard deviation, with a denominator of $n-1$. Measured time points were selected at approximately equal intervals on the logarithmic time axis for clarity. Colors progress from blue at 5 °C to red at 60 °C. Replicate counts at 5, 10, 20, 30, 40, 50 and 60 °C, respectively, were: BBG, $n$ = 3, 3, 3, 4, 4, 3, 3; KBG, $n$ = 3, 2, 3, 3, 3, 3, 3; PBG, $n$ = 4, 4, 4, 3, 3, 4, 3; LG, $n$ = 4, 4, 3, 3, 3, 3, 3; MBG, $n$ = 4, 3, 3, 3, 3, 3, 4; and PPG, $n$ = 2, 4, 4, 4, 4, 3, 3. No inferential statistical tests were performed; therefore, no $P$ values are reported.

## References

1 Shen, P., Ha, S. M. L., Peng, J., Landman, J. & Sagis, L. M. C. Role of pulse globulins and albumins in air-water interface and foam stabilization. *Food Hydrocolloids* **160**, 110792 (2025). https://doi.org/10.1016/j.foodhyd.2024.110792

2 Boonkor, P., Landman, J., Gamonpilas, C. & Sagis, L. M. C. Interfacial and foam-stabilizing properties of Mung bean and Pigeon pea proteins obtained from wet conventional extraction. *Food Hydrocolloids* **178**, 112681 (2026). https://doi.org/10.1016/j.foodhyd.2026.112681